\documentclass[11pt,a4paper]{article}
\usepackage[margin=25mm]{geometry}
\usepackage{balance,fix-cm,fontspec,array,booktabs,xcolor,multicol,graphicx,fancyhdr}\usepackage{amsmath,amssymb}
\usepackage[super,sort&compress,numbers]{natbib}
\usepackage[unicode,hidelinks]{hyperref}
\newcounter{stable}
\newcounter{supplement}
\definecolor{ink}{HTML}{161D26}
\definecolor{sea}{HTML}{235E9B}
\definecolor{soft}{HTML}{EDF2F8}
\definecolor{rust}{HTML}{C55416}
\definecolor{grey}{HTML}{5D6673}
\definecolor{mist}{HTML}{E8EBED}
\newcommand{\Title}{The Limits of Benchmark-Based Capability Measurement}
\hypersetup{pdftitle={\Title},pdfauthor={Heng Zhao},pdfsubject={BCI v0.9.4 editorial revision 2}}
\newcommand{\running}{}
\colorlet{ink}{black}
\newcommand{\hd}[1]{\par\addvspace{8pt}\noindent{\bfseries\fontsize{12}{14}\selectfont #1\par}\nobreak\vspace{2pt}\noindent\ignorespaces}
\newcommand{\major}[1]{\par\noindent{\bfseries\fontsize{14.4}{17}\selectfont #1\par}\vspace{4mm}}
\newcommand{\note}[1]{\par\noindent{\sffamily\fontsize{9}{11.4}\selectfont #1\par}}
\newcommand{\smalltable}{\setlength{\tabcolsep}{3.5pt}\sffamily\fontsize{8.5}{10.5}\selectfont\renewcommand{\arraystretch}{1.14}}
\newcommand{\txt}{\fontsize{10.5}{12.40}\selectfont}
\newcommand{\two}{\begingroup\txt\noindent\ignorespaces}
\newcommand{\fin}{\par\endgroup}
\newcommand{\startfig}{\par\noindent\begin{minipage}{\linewidth}\centering\sffamily\fontsize{8.5}{10}\selectfont}
\newcommand{\closefig}[1]{\par\end{minipage}\par\vspace{2mm}\note{#1}}
\newcommand{\barhead}[1]{\par\noindent{\sffamily\bfseries\fontsize{10}{12}\selectfont #1\par}\vspace{1.4mm}}
\newcommand{\SEP}{\par\vspace{3mm}\hrule height .35pt\vspace{3mm}}
\title{\Title}
\author{Heng Zhao\\[2pt]\small Independent Researcher, Beijing 100071, China}
\date{}

\begin{document}\color{ink}
\pdfbookmark[1]{Article}{article}
\raggedbottom\maketitle
\begin{abstract}
What can a benchmark score tell us about success under a different testing condition? We examine what can be recovered from a score, what it helps predict and how it affects decisions. In a lookup study, 178 of 512 pairs of model states tied on the original score. In 71 of those pairs, only one state passed both additional prompts. Even when all four original answers matched, 57 of 124 pairs split. The answers therefore cannot exactly recover the observed outcomes. These splits alone do not establish differences in underlying success probabilities. Using the observed outcomes retrospectively, we found that checking at most two positions per pair sufficed for exact acceptance. A single inspection set fixed across the archive required all eight positions to achieve zero false admissions. Scores still helped some forecasts and decisions in this archive. When both states scored full marks on the original test, using results from one additional prompt to select a state for the other yielded more successes than using history alone. With one extra question per state, the neighbouring prompt showed no advantage over direct testing on the target prompt. A six-dimensional framework guides the choice of further observations for a specified inference.

\end{abstract}

\pdfbookmark[1]{Benchmarking progress in artificial intelligence}{ch1}
\section*{Benchmarking progress in artificial intelligence}

Progress from one generation of models to the next often becomes visible because a set of test questions stays the same. When models built by different groups answer common questions under the same rules and scoring criteria, researchers can return to the problems that defeated earlier models and see which difficulties the new ones have overcome.

Much of the scientific value of a benchmark rests on this comparability. A successful demonstration establishes that a particular problem can be solved. A shared test set gives us a way to ask how widely that success recurs. Item records across successive models can show which difficulties have receded and which errors persist as the average rises.

The development of evaluation has also required researchers to change what they measure. Language model evaluations now compare performance across scenarios and metrics\cite{helm}. As models take on tasks for users, consistency over repeated attempts becomes an outcome in its own right. Artificial Analysis, for example, reports the fraction of AA-CalendarBench scenarios passed on all five runs\cite{aa}. Completing a scheduling task on one occasion and completing it on five successive trials call for different evidence.

Both practices serve a purpose. Fixing conditions makes a comparison interpretable. Varying them reveals how far the comparison travels. The second aim matters because our interest in a model’s answers to familiar test questions often lies in what they tell us about problems we have yet to test.

Consider mathematics. A test can tell us exactly how many problems a model solved. When we describe that score as a measure of mathematical capability, we may also want to know whether the model can recognise a familiar problem in unfamiliar notation, assemble steps into a proof or notice inconsistent assumptions before beginning a derivation. Which of these expectations does the score support?

Validating a score begins with the inference it is meant to support\cite{kane}. A systematic review of 445 language model benchmarks by Bean and colleagues brings this issue into focus for AI evaluation\cite{bean}. Prior studies have documented disagreement on individual cases among classifiers with similar error rates\cite{marx} and divergence in deployment among systems with similar test performance\cite{damour}.

For a particular use we can describe a system by its chance of meeting a stated criterion at each task, presentation and budget. Keeping those labels matters. Two systems that succeed on opposite halves of a test earn the same score, yet a user who needs only the first half would choose differently. Even the full list of individual probabilities leaves open how often several tasks succeed together.

Once a comparison fails to carry over, an evaluator must decide whether to reopen the logs or change the test. We trace that choice through a single archive. We restore the details that a score omits, down to the exact answer to each of four queries in a setting. We then check whether information that separates records also improves forecasts or leads to more successful choices. Finally, we use six dimensions to examine how the observations needed change with the claim about capability.

\section{From observed performance to inferred capability}

Even a test with an impeccable answer key needs an account of why success on its items provides evidence for the capability we name\cite{freies}. That account requires us to specify the conditions to which the claim applies.

Accounts of capability distinguish whether a system attempts a task from how reliably it succeeds when it tries\cite{harding,voudouris}. We focus on the aspect of capability that can be examined through task outcomes. For a given goal, representation, information supply, mode of interaction and resource budget, we characterise capability on that task by the probability that the system meets the goal. A single answer contributes one observation. Estimating reliability requires specifying the population of problems or repeated attempts over which success is assessed.

This working definition keeps each probability attached to the conditions under which it applies. For an underspecified problem, asking a well-chosen question may be essential to success when clarification is allowed. A test that requires an immediate answer observes performance under a different constraint. Including the interaction rule in the description of capability makes clear which undertaking the result concerns.

A benchmark samples combinations of tasks and conditions. Mean accuracy then weights the observed outcomes and reduces them to one number. In this sense a score is a low-dimensional projection of a system’s performance across tasks and conditions. To compare average accuracy on the original test set, that reduction preserves exactly the quantity required.

Write $x=(t,c,b)$ for a task, its presentation and interaction conditions, and the available budget. Fix the system boundary and the source of variation across attempts. For a binary goal $L_x$ and response $Y_M(x)$ our working description is the indexed function
\[
\mathcal A_M:\Omega\longrightarrow[0,1],\qquad x\longmapsto p_M(x)=\Pr\{L_x(Y_M(x))=1\}.
\]
For fixed items $x_i$ with weights $w_i\ge0$ summing to one, write $X_i$ for observed success. Before using the score to reason about an entire workflow, it helps to identify the quantity it estimates.
\[
\widehat S_B=\sum_i w_iX_i,\qquad E[\widehat S_B]=S_B(M)=\sum_i w_i p_M(x_i).
\]
Linearity gives the result because $E[X_i]=\Pr(X_i=1)$. The weighted mean lies between the smallest and largest marginal probabilities. Independence is unnecessary, provided each probability reflects the actual protocol, including earlier responses that may change a trial.

Now let $U$ be a fair bit. Two outcomes $(U,U)$ and $(U,1-U)$ have the same success probability on each item. Both succeed together with probability $1/2$ in the first case and zero in the second. In general, for success events $A_i$ with positive prefix probabilities,
\[
\Pr\Big(\bigcap_{i=1}^n A_i\Big)=\Pr(A_1)\prod_{i=2}^n\Pr\Big(A_i\mid\bigcap_{j<i} A_j\Big).
\]
Each conditional factor divides a prefix probability by its predecessor, so the intermediate terms cancel. A zero prefix already rules out joint success. For a user who needs the whole workflow, the missing information concerns dependence. One can measure the workflow itself as a task in $\Omega$.

\hd{Target-relative incompleteness}
All measurement leaves out detail. Which omissions matter depends on the intended inference. We apply an identifiability criterion\cite{luo} to paired records across conditions. We first specify a \textbf{target outcome}, such as success on an entire set under a different prompt. We then specify the \textbf{original record} available for inference, such as a total score or the individual answers.

\begin{figure}[htbp]\startfig\includegraphics[width=\linewidth]{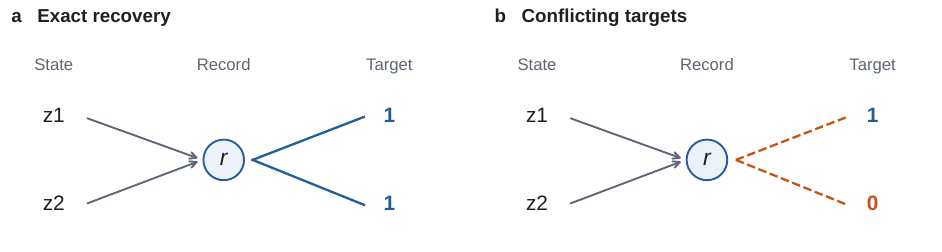}
\refstepcounter{figure}\label{fig:criterion}\closefig{\textbf{Fig. \thefigure{} | A test of what a record can determine.} A deterministic rule must give identical verdicts for identical inputs. One split refutes exact recovery for that target. The same record may still improve estimates of how often the target is met.}
\end{figure}

\textbf{Criterion.} If two records agree on every field available to a rule but the target outcomes differ, no deterministic rule using only those fields can recover both observed outcomes exactly (Fig.~\ref{fig:criterion}). The record is incomplete for that recovery task.

Let $Z$ be the admitted cases, $O$ the retained fields and $G$ a single-valued target. In a replay, each $z$ identifies an archived execution including any randomness. A decoder receives only $O(z)$.

\noindent\textbf{Exact recovery on a specified domain.}
\begin{equation}
\exists h:\ G=h\circ O\quad\Longleftrightarrow\quad\forall z,z^\prime\in Z,\quad O(z)=O(z^\prime)\ \Rightarrow\ G(z)=G(z^\prime).
\end{equation}

\noindent\textit{Proof.} Substituting equal inputs into $h$ proves necessity. Conversely, for each attained record $y$, the set $\{G(z):O(z)=y\}$ is nonempty and contains at most one element. Define $h(y)$ to be that element. This defines recovery on the image of $O$. Extension beyond it needs a default value.\hfill$\square$

Two systems with equal success probabilities could still produce different outcomes on one trial. A split settles the question of exact recovery for those records while leaving the difference in underlying probabilities open.

A useful consequence is that we can locate the loss. Let $R$ denote the detailed record, $S=g(R)$ its published score and $W(O,G)$ the pairs equal on $O$ but different on $G$.

\noindent\textbf{Aggregation and coverage for the same target.}
\begin{equation}
W(S,G)=W(R,G)\ \dot\cup\ \{(z,z^\prime)\in W(S,G): R(z)\ne R(z^\prime)\}.
\end{equation}

\noindent\textit{Proof.} Equal detailed records imply equal scores. Within the score conflicts, equality and inequality of the detailed records are mutually exclusive and exhaustive. Only the second set can be separated by reopening the log. Adding a field $H$ leaves precisely $W(R,G)\cap\{(z,z'):H(z)=H(z')\}$ because a pair of fields agrees only when both agree. Thus the added field repairs all remaining conflicts exactly when it separates each one.\hfill$\square$

The distinction concerns the fields allowed here. More trials can still be necessary to estimate a probability.

The conclusion changes with the target. Equal totals settle whether two performances fall on the same side of a common pass mark. To determine whether the errors occurred on the same items, we need item records. For a forecast of success on a later test, a score can remain informative even when identical scores have accompanied different outcomes. To judge the benefit of acting on a forecast, we must also examine the choices it changes for better and for worse.

\section{Capability differences beyond benchmark scores}

\hd{Variation across evaluation protocols}
Which model answered more questions correctly on MMLU, GPT-4 or Gemini Ultra? The Gemini team reported both orderings on the same test set. With a majority vote over 32 sampled chains of thought, GPT-4 scored 87.3\% and Gemini Ultra 85.0\%. The team also evaluated a rule that deferred to a greedy answer when confidence fell below a threshold tuned separately for each model on validation data. Under that rule Gemini Ultra led with 90.0\%. GPT-4 again scored 87.3\%\cite{gemini}.

Each comparison identifies the more accurate combination of model and answer-selection rule on these items. Together they reveal something a single ranking obscures. The model that initially trailed gained more under the alternative procedure. Taking its first score as a ceiling on performance on these questions would have led to the wrong conclusion.

There is a quieter detail in the comparison. GPT-4 received the same reported accuracy twice. Did it get the same questions right? Corrections on some items could offset new mistakes on others while leaving the mean unchanged. Paired answers from the two procedures would settle that question.

A harder question arises if we have access only to the first evaluation. Could we have seen the later advantage in the original answers? Published totals alone cannot tell us. We turn to a lookup study with item records across conditions to distinguish two ways information can be missing. Explaining the commercial models’ reversal would require their own run records.

\hd{Paired records and the joint pass criterion}
The lookup study contains 128 settings, called worlds in the archive. In each world a model must select the correct symbol for each of four queries. The archive stores the token identifier of the first-choice answer. Even when both states are wrong we can tell whether they chose the same wrong answer.

Each set of four questions appears under three prompts. The four answers to the \textbf{ordinary} prompt form the original record. The two additional prompts are labelled \textbf{inventory} and \textbf{choices} in the archive. We refer to them together as the menu prompts. The target is a \textbf{joint pass}, defined as eight correct answers across both additional prompts. This requirement prevents success under one condition from compensating for failure under the other.

A state is a model checkpoint specified by size, training step and training seed. Within each world we pair states of the same size and step, labelled by seed. We use model for the underlying architecture or family and system when the evaluation also involves interaction or response selection. The two states face the same queries and targets. The ordinary prompt contains 19 input tokens. Each menu prompt contains 30 and lists the same four values in the same order. Only two token positions differ between the menu prompts, in the headings “Table values” and “Choices”. Small formatting changes can affect answers\cite{sclar}. This design lets us examine how well a choice transfers even between closely related prompts.

Pairing within a world gives the two states the same answer key and the same opportunity to fail. Otherwise two identical answer strings could earn different marks simply because the questions differed. We vary what the evaluator retains from this comparison. This lets us ask how much of a discrepancy can be resolved without making another model call.

\begin{figure}[htbp]\startfig\includegraphics[width=\linewidth]{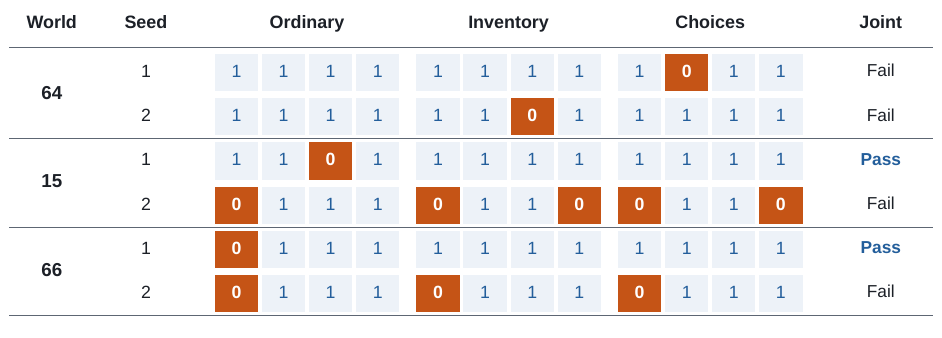}
\refstepcounter{figure}\label{fig:menu}\closefig{\textbf{Fig. \thefigure{} | What the total conceals.} Each row shows correct (1) and incorrect (0) answers for the same four queries under three prompts. In world 64 both seeds fail jointly, but each passes a different prompt alone. In worlds 15 and 66 the target stays fixed. The ordinary errors differ in position only in world 15. In world 66 even the four original token identifiers agree. All examples use 410 million parameters at step 16,000 and were selected retrospectively.}
\end{figure}

\hd{Information lost through aggregation}
Consider world 64. Both states with 410 million parameters at training step 16,000 answered all four ordinary items correctly. Both then got seven of the eight menu items right. Both failed the joint requirement. Opening the menu records reveals that seed 1 missed only the second choices item and seed 2 only the third inventory item. Require a perfect inventory and only seed 1 qualifies. Require perfect choices and only seed 2 qualifies (Fig.~\ref{fig:menu}).

Among the 112 ordinary-perfect pairs (both states correct on all four ordinary questions), compare agreement in total menu hits with agreement in the two prompt pass indicators. The counts for both, total alone, indicators alone and neither are 42, 4, 1 and 65. Worlds 64 and 125 at 410 million parameters and step 16,000 witness the two directions. In the latter, scores of $(3,3)$ and $(2,1)$ both give two failures.

Retaining both menu counts suffices for either summary, by addition or by testing each count against four. Neither summary locates a missed item.

The total of seven already settles the joint decision. What it loses is which prompt each seed passed. This is \textbf{aggregation loss} for the two single-prompt decisions. The item log contains both answers.

Now fix the target at a joint pass and restrict the record to the ordinary prompt. In world 15 both seeds scored three out of four. Seed 1 missed the third item and seed 2 the first. Only seed 1 passed jointly. Restoring the marks distinguishes the two records, although the marks alone give us no rule for deciding which error is more likely to be corrected.

\hd{Identical benchmark responses, divergent subsequent behaviour}
In world 66 the same two states faced a first question whose correct answer was 18536. Both chose 9729 under the ordinary prompt and answered the other three questions correctly. They earned the same score, made their mistake on the same item and even chose the same wrong answer.

Under both inventory and choices, both states changed their first answer. Seed 1 switched to the correct 18536 each time. Seed 2 switched to a different wrong answer, 19887, each time. Both remained correct on the other three items. Only seed 1 achieved a joint pass. A measure of whether an answer changed with the prompt would again treat the states alike. Both responded to the change. Only one benefited.

Worlds 15 and 66 have the same ordinary scores and the same joint outcomes. Only in world 15 can we distinguish the seeds by reopening the ordinary log. In world 66, no common reweighting of the answers can separate them. We call this \textbf{insufficient observational coverage} for the joint decision. The ordinary test never asked how the states would respond to the two additional prompts. The split occurs below the ceiling.

There are two steps to interpreting world 15. The location of the error tells the records apart. To select the successful seed we would also need a reason, available before observing the menus, to favour one error location over the other. World 66 removes even that first opportunity. This is why we count the pairs that remain indistinguishable before testing a selection rule.

\hd{The inference across conditions}

A change of prompt often changes answers. Does that observation alone show that the first test was insufficient? For fixed conditions $c_0,c_1$, let $R_z(c)$ be the response record and $L_1$ the new acceptance rule.

A change of answer can be entirely predictable. To see this, distinguish what we observe from what we want to recover.
\[
O(z)=R_z(c_0),\qquad G(z)=L_1(R_z(c_1)).
\]
In a binary case let $G(z)=1-O(z)$. Every answer changes and $O$ still determines $G$. Now take two identical initial answers and flip just one. The split violates the recovery criterion even though one answer stays fixed. In world 66 the four ordinary tokens are the record and the eight-item joint pass is the target. Their split supplies exactly the second kind of evidence.

\hd{Divergence across matched records}
\begin{figure}[htbp]\startfig\includegraphics[width=\linewidth]{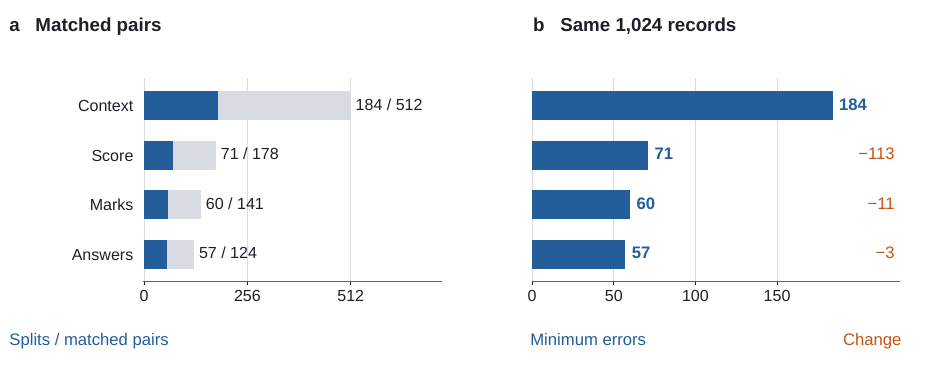}
\refstepcounter{figure}\label{fig:record}\closefig{\textbf{Fig. \thefigure{} | Two views of the same loss of information.} a, Pairs with different joint outcomes among those still matched. b, Fewest in-sample classification errors by a deterministic rule on the same 1,024 records at each resolution. Each row retains world, model size and training step. Within each stratum the answer key is fixed, so answers determine marks and marks determine the score. Orange gives the change from the preceding row.}
\end{figure}

How far does this distinction extend beyond the two examples? Two model sizes and two training steps gave four comparisons over the same 128 worlds, or 512 pairs. Figure~\ref{fig:record} follows the same pairs as we allow the record to contain more information.

In the full panel, 184 of 512 pairs split on joint pass status. Of the 512 pairs, 178 tied on the ordinary score. In 71 of those 178 pairs only one state achieved a joint pass. Restoring the marks distinguished 11 of the 71. Restoring the actual answers distinguished another three. Specific wrong answers can carry information in multiple-choice measurement\cite{fei}. A difference in the record gives a predictor something to use, but does not tell us which state will succeed.

In the 124 answer-matched pairs, all four first-choice tokens were identical within each pair. Of these, 57 split on joint pass status across 48 worlds. Most of these pairs had reached the ceiling on the original test. There were 54 splits among the 112 ordinary-perfect pairs and three among 12 below-perfect matches (Supplementary Table~\ref{st:1}). World 66 is one of those three cases.

Of the 71 conflicts among tied scores, reopening the log thus separates 14. The remaining 57 occur in all four size and step comparisons. One group contributes 29 of them, whereas another contains only four exact matches and a single split. Pooling is useful for counting unresolved cases. Treating the pooled fraction as a typical rate for a model would give disproportionate influence to groups in which matching was easier.

The denominator in Fig.~\ref{fig:record}a shrinks whenever a pair becomes distinguishable, even if both states passed. To measure the gain on a fixed population, we keep all 1,024 records. Let $C$ denote the world, model size and training step. Our rule can vary with $C$, but cannot see the seed. We successively give it the score, the ordered marks and the first-choice tokens.

Within each stratum a pair with different outcomes forces one error as long as its records coincide. Once the records differ, a table fitted to these very outcomes can store each label separately. Pairs with the same outcome never force an error. The smallest error count thus falls from 184 with $C$ alone to 71 with the score, 60 with marks and 57 with answers (Fig.~\ref{fig:record}b). Relative to context alone, the score removes 113 forced errors. All further detail in the four answers removes another 14. This accounting measures what the archive permits a table to memorise. Predicting a new case requires a rule for assigning its label.

Now restrict attention to the 248 records in the 124 exact matches. The key $(C,\text{answers})$ identifies a pair. If exactly one state passed, a common probability $p$ incurs a summed squared error of
\[
p^2+(1-p)^2=2(p-1/2)^2+1/2.
\]
Averaging equally over these 248 records gives minima of $57/248$ for classification error and $57/496$ for Brier loss. A table attains the former by choosing either label on a split and the latter by assigning probability $1/2$. Both reproduce the common outcome on agreements.

Without $C$, the evaluator sees only four tokens. The same strings recur across strata. The 124 pairs collapse to 87 distinct strings, and the minimum rises to 67 errors on the very same 248 records. The difference comes entirely from the information available to the evaluator (Methods).

\hd{How the available record changes the cost of inspection}

An evaluator may only need to know which question to check. Suppose the goal is still to accept a state exactly when it answers all eight menu items correctly. The evaluator selects positions before inspecting any menu answers and accepts if every selected answer is correct. Two states with the same visible record must face the same positions.

In world 66, checking the first inventory item rejects the failing state and admits the successful one. In world 64, both states fail, yet checking any single position admits at least one. These examples suggest that identifying the outcome and choosing a sufficient check require different information.

\noindent\textbf{A valid action need not reveal the state.}
\begin{equation}
\exists\pi,\ \forall z,\ \pi(O(z))\in A(z)\quad\Longleftrightarrow\quad\forall y\in O(Z),\ \bigcap_{z:O(z)=y}A(z)\ne\varnothing.
\end{equation}

\noindent\textit{Proof.} Let $A(z)$ contain the actions giving the correct verdict on state $z$. A rule sees only the record $y=O(z)$, so its action must belong to every $A(z)$ with that record. Conversely, choosing one action from each nonempty intersection defines a rule on this finite archive.\hfill$\square$

Here the action is a set of positions $D(y)$. Write $E_z$ for the mistakes of state $z$. A passing state clears every check. To catch every failure the evaluator must meet the condition
\[
 E_z\ne\varnothing\quad\Longrightarrow\quad D(O(z))\cap E_z\ne\varnothing\qquad\text{for every }z.
\]
We sought the smallest budget $k$ for which a rule can meet this condition with $|D(y)|\le k$ for every record. We used the archived outcomes to find the best sets in hindsight.

First allow a different set for each matched pair, using $C$ and the four ordinary answers. Of 124 pairs, 41 passed together, 57 split and 16 shared an error. Each of these pairs can be assessed with one position. Both states failed in each of the remaining ten pairs, with disjoint errors. Within any one pair there are at most two failing states. Choosing one mistake from each failing state therefore suffices with at most two positions per pair. Disjointness makes two necessary for those ten pairs. With just one check per pair, exactly ten false admissions remain at best.

\begin{figure}[htbp]\startfig\includegraphics[width=\linewidth]{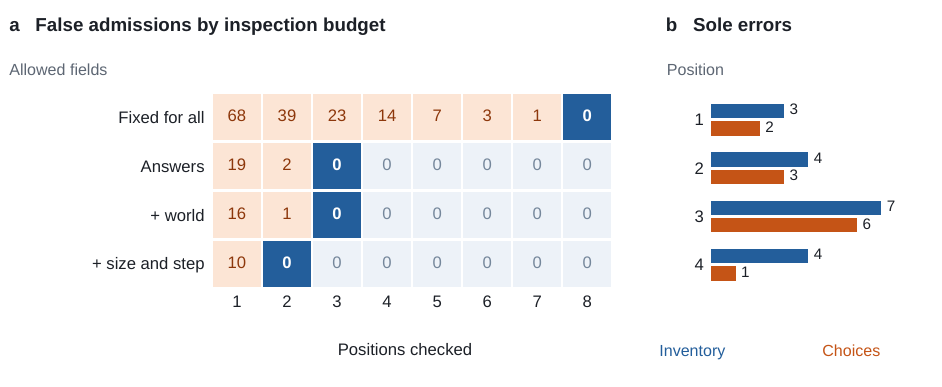}\refstepcounter{figure}\label{fig:budget}\closefig{\textbf{Fig. \thefigure{} | The information available when choosing an inspection.} a, Fewest false admissions among 109 failures in 248 records. Each row fixes which records share a set of positions. Blue marks the smallest budget reaching zero. b, Counts of states whose only error occurred at the indicated position under each prompt. We optimised the sets retrospectively using observed menu outcomes. In the protocol, each group uses a fixed set of positions regardless of the answers revealed during inspection.}\end{figure}

Now require the same positions across the entire archive of 248 records. Thirty states made exactly one mistake. Together their mistakes occurred at all eight positions (Fig.~\ref{fig:budget}b). Omit any position and a state that failed only there will pass inspection. One fixed position admits at least 68 failures. Zero false admissions require all eight positions.

Between these extremes, an evaluator who sees only the four ordinary answers can group the records by 87 answer strings. Exhaustive search over subsets of the eight positions leaves two false admissions with two checks and none with three (Fig.~\ref{fig:budget}a). Adding the world alone leaves one false admission with two checks. Additional context can therefore reduce errors even when the budget needed to reach zero stays fixed.

For the 57 splits, exact labelling from the original answers is impossible, yet one well-chosen check suffices in hindsight. The ten disjoint failures have the opposite property. A usable inspection policy would have to learn where to look without seeing the new outcomes. Our counts measure positions per state and exclude the cost of acquiring context or learning that policy.

The result also depends on which answers are available first. Reversing the order, 348 states passed both menus. Only 164 had a matching partner, forming 82 pairs. When checking the four ordinary items, 40 pairs passed together, 36 split, three shared an error and three failed with disjoint errors. The same reasoning applies, but these are different eligibility conditions on the same archive (Supplementary Fig. S1 shows the original direction).

\hd{Consequences for model rankings}
Local advantages can cancel across settings. In the comparison at 410 million parameters and step 16,000, they tended to favour the same state. The leader on the ordinary items trailed under each additional prompt.

Seed 2 answered 459 of 512 ordinary items correctly, compared with 426 for seed 1. Under the joint requirement of eight correct menu answers, the lead changed hands. Seed 1 passed in 67 worlds and seed 2 in only 33.

That comparison changed both the prompt and the unit of scoring. Even with equal numbers of errors, a system whose errors cluster in a few worlds could pass more worlds. We therefore returned to scoring individual items. Seed 1 led by 447 to 355 on inventory and by 446 to 371 on choices. Both comparisons retained the reversal. Requiring a perfect set can affect the margin, but the change of scoring unit alone cannot account for the direction.

\begin{figure}[htbp]\startfig\includegraphics[width=\linewidth]{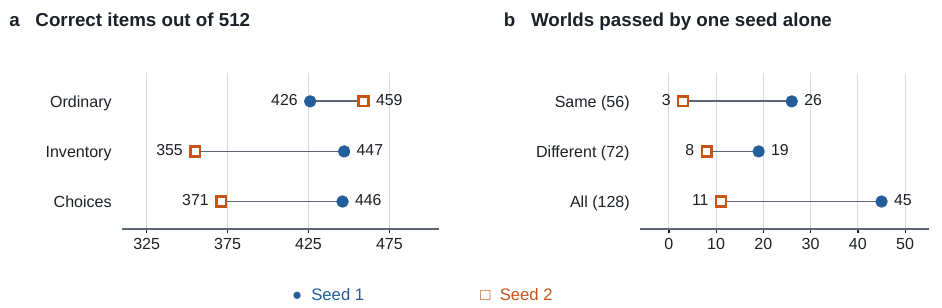}
\refstepcounter{figure}\label{fig:rank}\closefig{\textbf{Fig. \thefigure{} | A reversal traced to the original responses.} At 410 million parameters and step 16,000, seed 2 leads on ordinary items. Seed 1 leads on both other prompts. Panel b counts worlds in which only one seed answers all eight menu questions correctly. The first two rows partition the third by equality of all four ordinary tokens. The axes use different units.}
\end{figure}

To decompose seed 1’s lead of 34, we grouped worlds by whether all four ordinary first choices matched. Within a group, joint successes and joint failures contribute nothing to the margin. Each world in which only one state passes moves it in one direction or the other.

In the 72 worlds with different ordinary answers, seed 1 passed 27 and seed 2 passed 16, a lead of 11. In the 56 worlds with identical ordinary answers, only seed 1 passed in 26 and only seed 2 in three. The other 27 had the same outcome for both. Subtraction gives a net advantage of 23 worlds, accounting for most of the overall margin of 34 (Fig.~\ref{fig:rank}).

Excluding these 56 worlds leaves seed 1 ahead by 11. The matching records contributed substantially to the size of the reversal, although its direction did not depend on them. We chose this comparison retrospectively. Among the 28 pairwise orders of the eight states, six reversed between ordinary totals and joint passes. The leader remained unchanged (Supplementary Tables~\ref{st:3} and \ref{st:8}).

For a user keeping one seed across all worlds, the 26 wins against three favour seed 1 on the matched subset. For a user routing each world separately, choosing seed 1 throughout would still forgo three attainable passes. A rule that occasionally switches must recover more of those three than it loses among the 26. That asymmetry makes the constant choice a useful comparator.

A ranking can identify the leader across a panel and still conceal differences that matter on particular tasks. For someone using the ranking, the question becomes how much the score helps even when it leaves individual outcomes undetermined.

\section{Predictive and decision value of incomplete measurements}

A score can help us estimate how often a model will succeed even when it leaves individual outcomes uncertain. A better estimate might in turn change confidence in an existing choice without ever changing the choice itself. To distinguish these two kinds of value\cite{murphy}, we stayed with the lookup records and examined forecast errors, the choices that forecasts implied and the consequences of those choices.

Why might an incomplete score improve a forecast? For a binary success $Y$, let $O$ denote history and $H$ the current score. Write $p=E[Y\mid O]$ and $q=E[Y\mid O,H]$.

If we knew the conditional probabilities exactly, the reduction in expected squared error would be
\[
E[(Y-p)^2]-E[(Y-q)^2]=E[(q-p)^2]\ge0.
\]
Write $Y-p=(Y-q)+(q-p)$ and square. The cross term has mean zero conditional on $(O,H)$ since $E[Y-q\mid O,H]=0$. Taking expectations gives the equality. A choice between two states, however, depends only on the ordering of forecasts. Changing both estimates without changing their order leaves the decision fixed.

\hd{Better forecasts with unchanged choices}
The main recovery analysis used $C$ and four original answers. Now we compare forecasts based on each state’s pass rate in other worlds with forecasts that also use its current ordinary score.

We first estimated a pass probability from each seed’s history in other worlds. We then restricted that history to worlds where the same seed had earned its current ordinary score. Both rules chose the state with the higher estimated probability. We held out all menu outcomes for the target world together, keeping the result to be predicted out of the histories.

For the 410-million-parameter states at step 16,000, both were perfect on the ordinary items in 53 worlds. Conditioning on the score reduced mean squared probability error across the 106 records from 0.2341 to 0.2137. Both rules nevertheless chose seed 1 in every world and passed 39 times. The earlier comparison suggests why. A perfect score had a different history for each seed. Conditioning on perfection changed confidence about success without ever changing which seed looked better.

For a probability forecast, every move towards the observed outcome counts. For the decision to select one model, the improvement has a chance to deliver an extra success only if it changes which model comes first.

In practice the conditional means must be estimated. For lookup, holding out each world in turn gave losses of 0.196460 from the full history, 0.200763 from a uniformly sampled history the size of the score subgroup, and 0.172613 from the subgroup itself. The comparison controls the number of examples available for estimation. It motivates the same check when we turn to composition.

The random subset costs 0.004303 in mean loss relative to the full history. Selecting the same number of observations by score recovers 0.028150 relative to random sampling. All eight size, step and seed histories show lower loss with score matching than with either comparator. The improvement survives the loss of sample size in this task. Whether the resulting probabilities ever cross the decision boundary is a separate empirical question.

\hd{Where selection gains arise}
A second reversal provides a harder test. At 70 million parameters and step 143,000, seed 1 answered 39 more ordinary items correctly but seed 2 passed eight more worlds. Selecting the ordinary leader across the panel would favour seed 1 throughout. Within a world, however, the higher-scoring state can differ from the overall leader.

We separated the occasions on which each seed had the higher ordinary score. In the 58 worlds led by seed 1, it passed 24 times against 13 for seed 2. In the 33 worlds led by seed 2, that seed passed 18 times against six for seed 1. Whichever seed led locally passed more often in that subset. The overall ranking hides this pattern. We tested its value for selection by holding out one world at a time.

Across 128 worlds, selection by history passed 55 times and selection by score-specific history passed 63 times. The net gain of eight conceals substantial movement. The two rules chose differently 63 times. Fourteen switches rescued a failure, six lost a success and the other 43 left success unchanged. The frequency of changing a decision tells us little about its value.

\begin{figure}[htbp]\startfig\includegraphics[width=\linewidth]{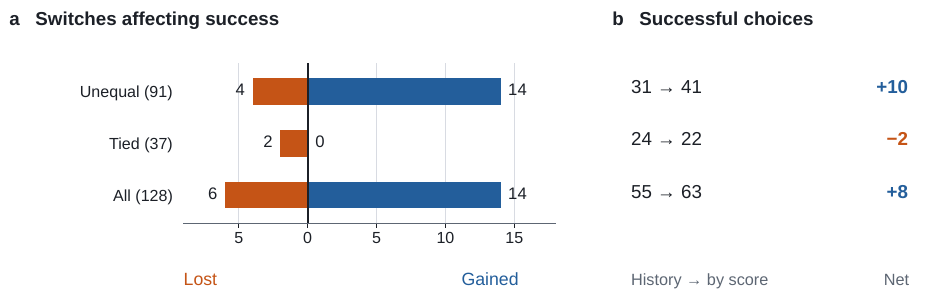}
\refstepcounter{figure}\label{fig:gain}\closefig{\textbf{Fig. \thefigure{} | The net gain came from unequal scores.} For the 70-million-parameter states at step 143,000, we compared selection by seed history with selection by score-specific seed history, holding out one world at a time. Bars count switches that changed success. Of the other 43 switches, both states passed in 10 worlds and neither passed in 33.}
\end{figure}

The net gain came entirely from worlds with unequal ordinary scores. In the 91 worlds with unequal ordinary scores, successful selections increased from 31 to 41. In the 37 ties, they fell from 24 to 22 (Fig.~\ref{fig:gain}).

A tied score can change a choice because it selects a different score-specific history for each seed. A score of three, for instance, calls up the occasions on which each respective state earned three. Even with these histories, none of the four groups showed a net gain in successful selections among ordinary-perfect pairs under either leave-one-world-out or eight-fold evaluation (Supplementary Table~\ref{st:4}).

A simpler rule made better use of these particular scores. Selecting the higher ordinary scorer in each world and using history to break ties gave 66 successes, compared with 63 for score-specific history and 55 for history alone. Across all 512 pairs this rule rescued 27 failures at the cost of 12 successes, raising the total from 219 to 234. By construction it offers no help when the ordinary scores tie.

\hd{Selection when both states earn full ordinary marks}
We tested whether a neighbouring prompt could guide selection in the 112 ordinary-perfect pairs across 82 worlds. To keep the new signal separate from the outcome, we now require a perfect set under just one target prompt. We can then use answers under the other prompt to guide selection.

With choices as the target, 50 pairs differed in success. The inventory answers differed in 46 of these pairs (Supplementary Table~\ref{st:7}). If only one state answered all four inventory questions correctly, we chose it. Otherwise we retained the historical choice for the target prompt.

Across all 112 pairs, this changed 16 choices. Eight rescued a failure, one lost a success and seven left the outcome unchanged. Successes rose from 91 to 98. Exchanging the prompts raised the count from 89 to 95. The same eight pairs account for every rescue in both directions.

The direct four-question test puts these gains in perspective. On choices, at least one state passed in 101 pairs. History missed ten of these opportunities and the neighbouring prompt missed three. On inventory the corresponding ceiling was 105, leaving sixteen opportunities above history and ten above the cross-prompt rule. Thus similar net gains of seven and six recover quite different shares of the available improvement. The ceiling uses the outcomes themselves and is attainable here only because the full target can be scored.

Consider the two states at 410 million parameters and step 16,000. Suppose we use choices to select a state for inventory. In worlds 77 and 64, history favoured seed 1 and only seed 2 passed choices. In world 77 seed 2 alone also passed inventory. In world 64, the errors we saw in Fig.~\ref{fig:menu} lay on opposite sides. The same decision to switch to seed 2 rescued a failure in the first world and lost a success in the second.

\hd{The value of a single additional question}
The four-question comparison leaves a practical objection. If the target prompt is available and its answers can be scored, why spend four queries testing another prompt? We gave each state one additional question and used the remaining three to assess the choice. For the same sampled question, we compared using the neighbouring prompt with using the target prompt directly. Both cost 30 input tokens per state. We chose the sole correct state when there was one and otherwise used the group's history on the remaining positions.

With choices as the target, both procedures succeeded on 84.38\% of selections, averaged over the four possible probe positions. With inventory as the target, success was 83.71\% after a choices probe and 84.82\% after a direct probe (Supplementary Table~\ref{st:9}). In neither direction did the neighbouring prompt outperform direct probing on this comparison. The first tie in averages conceals gains and losses on individual pairs.

\begin{figure}[htbp]\startfig\includegraphics[width=\linewidth]{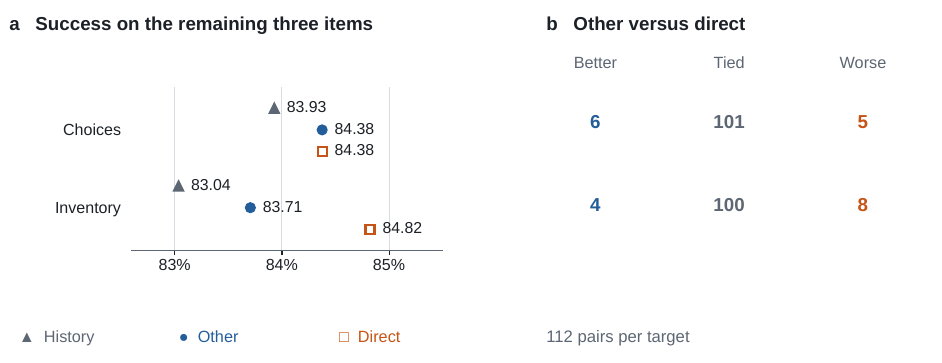}\refstepcounter{figure}\label{fig:add6}\closefig{\textbf{Fig. \thefigure{} | }One question at the same input-token budget. Each target has 112 pairs with four probe positions each. Success requires the selected state to pass the three remaining positions. Panel a uses a truncated horizontal axis to show small differences in success rates. Panel b compares the neighbouring and direct probes within each pair after averaging over positions. The size of a gain or loss can vary.}\end{figure}

On choices, averaging positions within each pair favoured the neighbouring prompt in six pairs and direct testing in five (Fig.~\ref{fig:add6}).

To locate the cancellation, consider the 448 pair-by-position decisions for each target. On choices the rules selected different states 22 times. Relative to direct probing, the neighbouring probe gained six passes and lost six. The other ten switches left success unchanged. On inventory, 24 switches yielded four gains, nine losses and eleven unchanged outcomes. The five excess losses account for the entire gap of 1.12 percentage points. Averaging positions within pairs, as in the figure, can hide offsetting switches even within one pair.

The four-question comparison asks whether the neighbouring prompt adds value to history when all four target positions count. The one-question comparison asks where to spend a query when only the other three positions count. The comparator and the outcome both change. The difference between the two results cannot tell us how much value was lost by cutting the budget.

An additional observation is guaranteed to preserve the best achievable expected utility only under appropriate assumptions. If the signal is free and can be ignored, every old policy is still available, so maximising over the expanded class cannot reduce value. Under a fixed budget, a probe may displace a better one.

\section{Dimensions of incompleteness in capability measurement}

\hd{More items and new conditions}
Would a larger ordinary test remove the ties? In all four comparisons the two seeds already differed in their total scores over the full 512 questions. The 57 splits concerned identical responses within four-query worlds. Holding the target world fixed and adding randomly sampled ordinary worlds, the expected number of these 57 pairs still matching exactly falls to 19.34 with eight questions and 2.73 with sixteen.

For a fixed matching world in a group with $m$ matching worlds, we sampled $k-1$ others uniformly without replacement. The chance that every first choice still matched is $ \binom{m-1}{k-1}/\binom{127}{k-1}$, zero for $k>m$. We summed this probability over the 57 original splits, retaining each original target. The numerator counts subsets drawn entirely from the other matches. The denominator counts all possible subsets. Linearity of expectation allows the sum even when pairs share worlds.

This archive also allows us to test the strongest version of the objection. Only six of 128 individual worlds distinguished all eight registered states by their four ordinary answers. Concatenating all 512 answers distinguished all 28 state pairs. A larger panel can therefore solve identification within this known roster. Predicting an outcome for a new state still requires evidence about the link between the record and the target.

Whether the test is large enough depends on the uncertainty we want to reduce. To estimate mean accuracy over a given distribution, a larger representative sample can improve precision. Careful sampling can sometimes estimate the original score with fewer questions\cite{tiny}. For success under another prompt, even a precise ordinary mean leaves the target behaviour unobserved. Its predictive value depends on the link between the two conditions.

Even the existing logs can separate every pair if we retain continuous values. For each ordinary answer we took the score of the correct token minus the largest score of any incorrect token before normalisation. Comparing the minimum of these four margins left no exact ties. Yet among the 112 ordinary-perfect pairs, choosing the larger minimum yielded just 82 successes for either four-question target, below both historical counts. A measurement can distinguish two records without telling us how to use the difference.

A large minimum margin certifies separation from the runner-up on the weakest original item. It gives no ordering of the two states after the prompt changes unless the relative advantage transfers. The 82 successes test that additional ordering assumption. They leave open whether a different use of the margins, learned on separate worlds, could help.

\hd{From component skills to complete tasks}
A different way to extend coverage is to work backwards from a task to the operations it requires and test each one. The appeal is considerable. A small repertoire of operations can support many tasks. If component performance determined performance in combination, a finite set of component tests could tell us about a much larger range of problems.

Press and colleagues documented successful subanswers followed by a failed composition\cite{press}. There are two plausible claims behind a decision to test only components. Let $O$ be the ordered component responses, $P(O)$ denote their joint correctness and $G$ denote success on a separately executed composite task.

The first claim guarantees success after two correct responses. The second asks whether a rule can recover the composite outcome for every component record.
\[
\forall z,\ P(O(z))\Rightarrow G(z)=1\qquad\text{versus}\qquad\exists h,\ G=h\circ O.
\]
Neither claim implies the other. If composition always fails, the constant zero function recovers its result, but one perfect component record refutes the guarantee. Conversely, let every perfect record succeed and let two identical imperfect records lead to opposite outcomes. The guarantee holds while recovery fails. A split among perfect matches refutes both. We therefore looked for two states tested on exactly the same component and composite questions.

We searched for this comparison in an archive of directed rings with eight nodes. Each answer here is the highest-scoring of eight permitted candidates. Lookup used the full vocabulary. The two tasks therefore test different response interfaces. In world 18 the successor of 1039 is 1390 and the successor of 1390 is 289. Two states gave both correct answers when asked separately. Asked to advance two steps from 1039, one selected 1039 and the other 289. We always matched the second single question using the true intermediate node. An error on the first question could therefore never change the second question used to assess that state.

Both steps had to have been asked separately. Only 42 of 128 worlds qualified. Across two layouts and three base models this yielded 252 pairs, of which 68 had perfect component answers on both sides. On the combined question five pairs succeeded together, 47 failed together and 16 split. Shared failures expose the cost of treating component scores as a guarantee. The 16 splits establish something further. Even knowing that both systems had actually produced both correct answers leaves their combined outcomes undetermined in these cases.

\begin{figure}[htbp]\startfig\includegraphics[width=\linewidth]{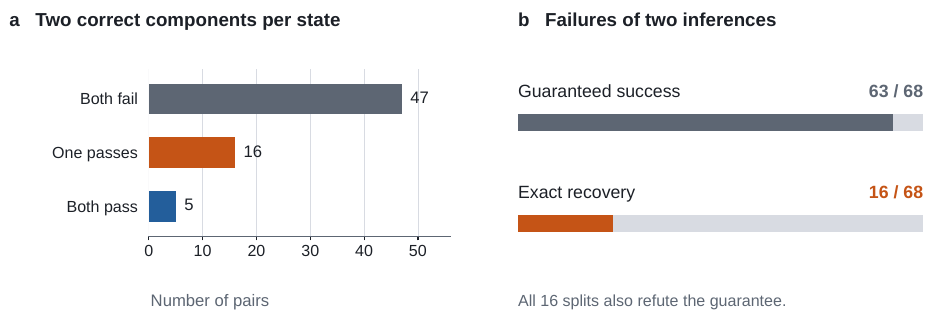}\refstepcounter{figure}\label{fig:add7}\closefig{\textbf{Fig. \thefigure{} | }Component success and composition. Panel a partitions the 68 pairs with both components correct on both sides. Counts overlap in b because each split includes a failure. Layouts and models reuse worlds.}\end{figure}

These two readings of the experiment differ even in their numerators. The guarantee fails in 63 pairs, but only the 16 split pairs rule out assigning the same outcome to both records (Fig.~\ref{fig:add7}).

Counting endpoints makes the distinction concrete. Of 136 executions with both steps separately correct, only 26 completed the chain. Even a selector told which state would succeed could cover at most 21 of the 68 pairs. In 47 pairs the missing ingredient cannot be supplied by choosing more carefully between the two available states. These cases call for a change to the task procedure or the candidate set.

One tempting explanation is that the systems could retrieve both relations but could not use the output of the first operation as the input to the second. That account would be more convincing if each relation were equally accessible in both forms of the task. To assess accessibility, we located the relation required for the second step on each task sheet.

The ordering of relations differed between the second single question and the combined question in all 84 matched chains. Requiring the relevant edge to retain its position among component-perfect pairs left just four pairs from a single world. Even those lacked the token positions actually presented to the models. The case for testing the complete task survives. The evidence for assigning the failure to retrieval, linking the two steps or their interaction is much weaker.

That distinction affects the next experiment. For determining whether the system delivered the required answer, the combined test has already served its purpose. For deciding whether to improve retrieval or composition, one would need to compare single and combined questions with layout held fixed, then vary relation position separately. The missing control depends on what we hope to learn from failure.

For prediction the pattern differed from lookup. Fixing the model and layout, leave-one-world-out loss was 0.142555 for all history, 0.145698 for an equally sized random subset and 0.147338 after grouping by component success. Finer information need not improve this fitted rule (Supplementary Fig. S2).

Only one of the twelve histories defined by base, seed and layout improved over the full history. Three improved over random subsets of matched size. Each history covers only 42 worlds, compared with 128 for lookup. The random control measures the average penalty for discarding examples within each task. It cannot equalise the two tasks' sample sizes or the strength of the relation between the grouping variable and the target. The comparison gives a reason to validate the grouping rule afresh before carrying it to a new task.

\hd{Choosing an observation for a specific inference}
Two questions guide the choice of a further observation. Where does the intended inference extend beyond the test? How did the evidence needed for that inference go missing? The six dimensions in Table~\ref{tab:checks} address the first question. Aggregation loss and insufficient observational coverage address the second. Both gaps can affect the same inference.

These are two ways evidence can be missing. Even a complete log of the relevant condition may contain too few trials to estimate reliability, or the task itself may poorly represent the capability of interest.

Consider composition. A score pooled across single and combined questions may conceal failures on combinations already tested. The item log can reveal them. If only single steps were tested, no breakdown of their scores supplies the missing two-step observation. Even a test that includes combinations may leave out the matched layouts needed to distinguish retrieval from composition.

Behavioural testing crosses capabilities with test types\cite{check}. We start with a proposed use of a result\cite{kane} and ask which observations would distinguish competing explanations for it\cite{luo}. Conditions, composition and representation concern changes in what a task demands. Mechanism, time and epistemic contribution extend the question to the process producing an answer, the next learning opportunity and the use of earlier work.

For each dimension $d$, specify a family $Q_d$ of designs. A design fixes the domain $Z_q$, the record $O_q$ and the target $G_q$. A failure of a universal guarantee in this family means
\[
\exists q\in Q_d,\quad\exists z,z'\in Z_q:\quad O_q(z)=O_q(z'),\quad G_q(z)\ne G_q(z').
\]
This is the negation of recovery for every design by the preceding argument. A family without comparisons provides no empirical test. The same update followed by a test can be described as a change of condition or a temporal comparison. The six families may therefore overlap.

\begin{table}[htbp]
\refstepcounter{stable}\label{tab:checks}\barhead{Table \thestable{} | Six dimensions for auditing an inference from a benchmark}
{\sffamily\fontsize{8.6}{10.7}\selectfont\setlength{\tabcolsep}{2pt}\renewcommand{\arraystretch}{1.16}
\noindent\begin{tabular*}{\linewidth}{@{\extracolsep{\fill}}>{\raggedright\arraybackslash}p{22.4mm}>{\raggedright\arraybackslash}p{26.0mm}>{\raggedright\arraybackslash}p{26.1mm}>{\raggedright\arraybackslash}p{32.6mm}>{\raggedright\arraybackslash}p{18.3mm}>{\raggedright\arraybackslash}p{24.4mm}@{}}\toprule
\textbf{Dimension} & \textbf{Intended inference} & \textbf{Alternative explanation} & \textbf{What to measure next} & \textbf{Example} & \textbf{Evidence and limits}\\\midrule
\textbf{Conditions} & Success transfers to a new prompt. & The prompt changes the information available. & Preserve full prompts and decoding rules. Match budgets across prompts. & Lookup & Observed splits. Closely related prompts.\\[5pt]
\textbf{Composition} & Two correct steps imply success on the combined task. & Reordering relations changes retrieval difficulty. & Match relation order and input positions across single and combined questions. & Directed rings & Observed failures. Cause unresolved.\\[5pt]
\textbf{Representation} & Equivalent problems meet the same deadline. & Run order affects the time to certify a solution. & Verify reconstructed solutions and counterbalance the order of runs. & Independent sets & Deadline splits. Timing controls missing.\\[5pt]
\textbf{Mechanism} & States producing the same answer are interchangeable. & Donor screening or the substitution itself affects the recipient. & Retain unscreened donors and match the disturbance caused by writing a state. & State substitution & Selected pairs. Mechanism open.\\[5pt]
\textbf{Time} & Equal responses imply equal progress with training. & Later updates use information outside the forward pass. & Verify initial tensors, optimiser state and subsequent batch order. & AdamW updates & Initial tensors unverified. A separate study matched binary answers.\\[5pt]
\textbf{Epistemic contribution} & Present success captures the value of retained work. & Other sources can replace or jointly reconstruct the result. & Fix the verifier. Compare isolated reuse with deletion and recombination. & Proof reuse & Deletion depends on the verifier.\\
\bottomrule\end{tabular*}\par}
\vspace{1mm}\note{A single inference can involve several dimensions. The checks distinguish possible explanations and include controls still to be run. The list remains open.}
\end{table}

To use the framework, identify two cases awarded the same credit, state why the intended use might require distinguishing them and choose an observation that separates competing explanations. The next four examples follow this procedure from the way a problem is expressed to the later use of work that earned no credit.

\hd{Problem representation and conditions of solution}
The ring task exposed a prerequisite for studying representation. We need a reason to believe that a change in presentation leaves the underlying problem intact. Optimisation offers an opportunity to examine that premise directly. Agreement on the optimal value, the set of optimal solutions and the feasible set imposes three distinct requirements\cite{equiv}.

ModelEquivBench distinguishes feasible sets, optimal values and sets of optimisers\cite{equiv}. First consider what an equivalent reformulation protects. Map solutions back to common coordinates. Let $F_r$ and $f_r$ be the feasible set and objective for formulation $r$, and $K_b(r)$ indicate certification by budget $b$.
\[
 F_1=F_2=F,\quad f_1|_F=f_2|_F\quad\Longrightarrow\quad \arg\max_{x\in F} f_1(x)=\arg\max_{x\in F} f_2(x).
\]
For an optimum $x$ of the first problem and any feasible competitor $y$, $f_2(x)=f_1(x)\ge f_1(y)=f_2(y)$. Exchange the two formulations for the reverse inclusion. No runtime appears here. A verifier that must read every constraint can exhaust a fixed budget on one redundant copy of a valid constraint. The feasible set and optimum can stay fixed while $K_b$ changes.

Even agreement on an optimiser leaves open whether it can be verified and certified in time. An independent-set archive compared formulations retaining every edge constraint alongside clique constraints with formulations omitting the edges already covered by cliques. In 91 of 120 pairs the reconstructed solutions were flagged as identical. In 47 of those, only one side completed verification and certification of optimality within five seconds. The solution flag could not recover compliance with the deadline.

The archive records 44 joint completions and 47 completions by the second formulation alone among the 91 matches. The latter include 19 cases in which the first formulation ran earlier and 28 in which it ran later. Simply labelling the later run as the winner would therefore fail in one ordering. Since the match was defined after solving, the comparison addresses the reliability of a solution flag as a certificate of timely delivery. It cannot estimate the advantage of assigning a new instance to a formulation before solving.

The five-second cutoff does not rank completion times when both runs finish within budget. Attributing timing to representation requires recovering the solution vectors, counterbalancing run order and repeating the timing. A mathematical check can secure an inference about solutions while a timing record shows why meeting a deadline requires its own measurement.

The reverse inference is more demanding. Could an evaluator who knew the optimal value at every positive price reconstruct which plans were legal? Positive prices hide a plan whenever a feasible extension is available. In fact those values determine exactly the subsets of feasible plans, called the downward closure (Technical note A). This tells us which follow-up questions can still be informative.

Consider the family $\{\emptyset,A,B,C,AC\}$, where letters denote steps and the empty plan is required. Every family with this coverage must retain the maximal plans $B$ and $AC$. Only membership of $A$ and $C$ can vary. Asking about both identifies the family. One binary query cannot distinguish four possibilities. Even confirming this particular family takes two membership queries, since either unqueried bit could change.

This distinction tells us what to ask next. If $A$ alone is deleted, $AC$ still strictly dominates it at positive weights. With $w_C=0$ and $w_A>w_B>0$, the deletion changes the tie for first place but preserves the optimum value. Excluding $C$ at the same ordering changes even the value. The inference concerns exact optimisers on a specified family. A noisy accuracy score provides weaker evidence.

\hd{Mechanism and the interchangeability of internal states}
Even a record of both solution and time leaves some claims about the process unresolved. In studying internal computation, one may want to infer from two correct answers that the underlying states played the same role. One way to give this proposal an observable consequence is to let each state act in the same receiving context\cite{geiger}.

Write $a(z)$ for a donor's answer, $h(z)$ for the inserted value and $J$ for the same deterministic recipient readout. For a given answer $u$ let $H_u=\{h(z):a(z)=u\}$. An output difference is informative only insofar as the rest of the path to the recipient is fixed.
\[
\exists g,\ J(h(z))=g(a(z))\ \ (\forall z)\quad\Longleftrightarrow\quad |J(H_u)|=1\ \ (\forall u\in a(Z)).
\]
If $g$ exists, all inserted values associated with $u$ have the same readout $g(u)$. Conversely define $g(u)$ by the unique readout in $J(H_u)$. Different recipient outputs imply distinct inserted values under the assumed common map. The converse fails for a constant $J$. The comparison therefore calls for a consequential intervention, rather than a distance between hidden states alone.

In an archive of substitutions, 186 selected pairs of donor states shared a correct first choice. In 33 pairs only the first donor yielded a correct receiving answer and in seven only the second did. Agreement at the original output therefore failed to guarantee interchangeable effects. Substitution itself can also disrupt the computation. Attributing a split to distinct original mechanisms requires an account of donor selection and matched controls for the disturbance caused by substitution.

Of the remaining pairs, five succeeded on both sides and 141 on neither. These controls on interpretation apply to the selected pairs only (Supplementary Fig. S4b).

A receiving failure with both donors is compatible with a recipient that is insensitive to which donor was used. The 40 discordant pairs are more informative for the proposed substitution. Holding the recipient fixed, exchanging the donor changes correctness. The imbalance of 33 against seven would matter for a policy choosing between donor roles only if those roles could be assigned before observing the outcome and the selection process carried over to new cases.

\hd{Current performance and subsequent learning}
Substitution deliberately disturbs a computation. Continued training raises a more familiar question. Even if two systems agreed on every test we could administer today, would they learn alike from the same data tomorrow?

With AdamW, the next update uses statistics of previous gradients that an ordinary forward pass need never read. Gao and colleagues studied these histories in relation to later validation loss at fixed weights\cite{gao}. This illustrates a particular difficulty for measurement. A variable that plays no part in producing an answer cannot be observed directly by repeating queries to the same interface. An update can give it a consequential role.

To see which assumption permits extrapolation, let $R$ be the current readout and $U$ the same update on a domain closed under it. If the input sequence varies by step, include the clock in the state.

If equal readouts remain equal after one update for every pair, then any specified function $g$ of a later readout can be recovered from the initial one.
\[
\left[\forall z,z^\prime,\ R(z)=R(z^\prime)\Rightarrow R(Uz)=R(Uz^\prime)\right]\ \Rightarrow\ \forall k\ge0,\ \exists h_k,\quad g\circ R\circ U^k=h_k\circ R.
\]
Start with equal records. Applying the premise at each successive pair of states preserves equality by induction. Applying the same $g$ and using the recovery criterion proves the claim. A constant $g$ shows that stability of every intermediate readout is stronger than necessary. To see how the premise can fail, let $R(u,v)=u$ and $U(u,v)=(v,v)$. States $(0,0)$ and $(0,1)$ agree initially but have different readouts after one step.

If two states give identical deterministic answers to every permitted static query without changing state, even adaptive testing cannot separate them. Equal transcripts imply the same next query or stopping decision and hence equal extended transcripts. Induction starts at the empty transcript. Agreement on one finite test does not supply the premise.

The protocol specified common weights and first moments at step 8, a shared training clock and the same subsequent batch order. Only the source of the second moments was to differ. At step 64 the number of fully correct blocks differed in 17 of 24 pairs. The critical limitation lies at the start. The surviving hit records cannot verify the initial tensors. The protocol identifies state worth preserving in a test of future training behaviour. The observations do not establish a controlled causal effect from verified initial states or a prospective predictor of learning potential.

Of the seven comparisons with equal block totals, three still differed at item level. Those differences would be relevant for deciding which particular questions to revisit.

Of the 17 unequal totals, two reverse the ordering by correct items. In N07/Q the left branch answered 1,317 more items correctly, yet completed no block against 33 on the right. In N09/Z the same reversal occurs with a lead of just 29 items and a deficit of one block. An extra correct answer changes the all-pass count only when it removes the last error in its block. The practical consequence depends on whether a user can keep partial work.

\hd{The cost of indistinguishable starting records}

A numerical forecast admits a sharper question. How small can its worst error be if the starting record forces the same forecast on both branches?
\[
\min_{r\in\mathbb R}\max(|a-r|,|b-r|)=\tfrac12|a-b|.
\]
By the triangle inequality $|a-b|\le |a-r|+|b-r|\le2\max(|a-r|,|b-r|)$. Setting $r=(a+b)/2$ makes both inequalities equalities.

In a separate retrospective training comparison (U1), 145,152 initial binary responses matched across two panels. On the original panel after further training, 3,024 and 1,730 blocks passed. A common estimate based on those initial bits alone incurs at least 647 blocks of absolute error on one branch, attained at 2,377. Continuous margins differed on every initial item and four-way choices differed on 104. The bound depends on withholding those fields.

For an evaluator deciding what to store before training resumes, the distinction matters. A single differing choice can separate two known branches in a table. Choosing the branch with the larger eventual gain requires a mapping from that difference to the direction of learning. The midpoint bound quantifies the cost of suppressing the distinction. It offers no estimate of the gain from retaining it.

\hd{Rankings under different acceptance requirements}

\begin{figure}[htbp]\startfig\includegraphics[width=\linewidth]{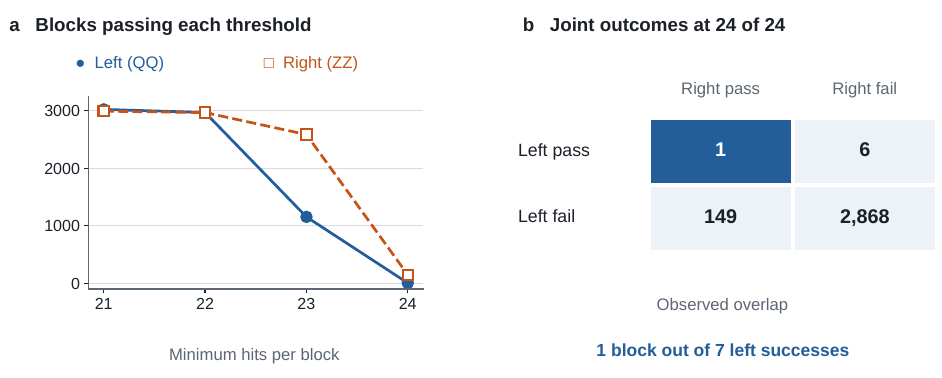}\refstepcounter{figure}\label{fig:add8}\closefig{\textbf{Fig. \thefigure{} | }Acceptance and retention for the same two endpoints. At thresholds 21 to 24, left minus right equals $+31,+1,-1431,-143$ blocks. The right panel counts the same blocks by identity. The branches share only one perfect block. Thresholds below 24 were examined retrospectively.}\end{figure}

Returning to the 24 training comparisons, suppose a user wants to replace a system on the strength of its total. Consider the same 3,024 blocks of 24 questions on two training branches (N12/Q). The right branch answered more questions correctly overall (69,179 versus 67,637). A user requiring 21 correct answers per block would favour the left branch by 31 blocks. At 23 the right branch leads by 1,431. The left branch had exactly 22 correct answers in 1,814 blocks, the right in only 382. Raising the requirement from 22 to 23 removes that concentration of left successes (Fig.~\ref{fig:add8}).

Across the 24 comparisons, six changed direction with the threshold, fourteen favoured one side at some thresholds and never the other, and four tied throughout (Supplementary Fig. S3). These branches share tasks and training history. The comparison describes how users could value fixed outcomes differently.

The question can be answered simultaneously for all common nondecreasing scores $f$ of the number $K$ correct in a block. Let $S_j(t)$ denote the fraction reaching threshold $t$ on branch $j$. A left lead is preserved weakly for every such score if and only if $S_L(t)\ge S_R(t)$ at every threshold.
\[
\overline f_L-\overline f_R=\sum_{t=1}^{24}\big[f(t)-f(t-1)\big]\big[S_L(t)-S_R(t)\big].
\]
Expand $f(K)$ as $f(0)$ plus the successive increments up to $K$, average and subtract. Each increment is nonnegative, proving sufficiency. Any violated threshold supplies its own indicator score, proving necessity. With $f(0)=0,f(24)=1$, the increments are convex weights. Mixing the two extreme threshold rules attains every difference between the smallest and largest threshold gaps.

A histogram suffices for this comparison. It omits which blocks pass. Among $n$ common blocks let $a$ and $b$ pass on the two branches and let $x$ pass on both.
\[
\max(0,a+b-n)\le x\le\min(a,b).
\]
The four cells $x,a-x,b-x,n-a-b+x$ must be nonnegative. Conversely, partitioning $n$ labelled blocks into these four sizes realises every integer in the interval at the level of counts. Subtracting the bounds on each side of $a+b=n$ gives width $\min(a,b,n-a,n-b)$. The totals alone therefore fix overlap precisely when one side passes all or none.

In N12/Q the left branch leads by one block at 22, even though 55 blocks pass only on the left and 54 only on the right. A difference of one conceals 109 changes in membership. At 21, every block passes on the left, so the two totals already determine the overlap. At 24, neither total determines which successes survive. A block histogram suffices for a common score depending only on the number correct. A user concerned with a particular service must also retain the block identifiers. These are comparisons of two branches, not a time series or a measured rate of forgetting.

\hd{Present success and reusable epistemic contributions}
Learning carries the effects of experience forward within a system. Scientific work offers another route. Even if the solver itself remains unchanged, an unfinished proof can leave results that others can test and use. A rule awarding credit only for a complete proof assigns all such contributions zero. How much does that zero tell us about the value of a research assistant to later work?

Suppose two records have the same original score and storage allowance. Let $V(a)$ indicate success with the candidate contribution available, and $B$ success with a common background alone. A useful target is positive marginal success $D(a)=V(a)\land\neg B$.
\[
W(O,D)\ne\varnothing\quad\Longleftrightarrow\quad B=0\ \land\ W(O,V)\ne\varnothing.
\]
When $B=1$, every positive increment is zero. When $B=0$, $D=V$ pointwise. These two cases exhaust the common binary background. To see why isolation and deletion must be distinguished, suppose either $a$ or $b$ suffices. Adding $a$ to an empty archive enables success. Removing it from $\{a,b\}$ leaves success unchanged.

A proof-reuse archive preserved two 17-bit records from the same source. Neither certified the earlier problem. Tested individually on a later problem, only one supplied a certificate. The records of equal length thus differed in use for this verifier and target. Was the source indispensable? Deleting the entire source removed certification when each remaining source was checked separately. A verifier allowed to combine the other sources still succeeded.

Across 256 streams, the first stored record alone succeeded in ten comparisons and the last alone in six. In a separate deletion analysis, removing sources that had not certified the original task reduced successful streams from 150 to 129 under separate checks and from 208 to 200 under recombination. In Supplementary Fig. S4c, deleting the same number of randomly chosen sources within each stream gives expected losses of 23.73 and 6.35 streams under the two verification rules. The observed losses of 21 and 8 therefore give no consistent evidence that the removed sources were unusually valuable. The individual example establishes the possibility of reuse.

Matching the streams across verifiers sharpens this point. Only four streams lost success under both rules. Seventeen lost it only under separate checks and four only under recombination. A stream that could never pass with separate checks has no success to lose under that rule. Recombination can both replace a removed source and make a new success depend on it. The two loss counts therefore refer to different sets of opportunities.

Credit for a reusable contribution therefore depends on the recipient, the alternatives available and whether the question concerns isolated usefulness or loss on deletion. Successful reuse alone leaves open whether retention beats solving the problem again when needed.

The same issue arises when a sender must compress a record before learning how it will be used. If the permissible outputs for three histories are $\{1,2\},\{2,3\},\{1,3\}$, every pair has an answer in common. No answer works for all three. Thus the pairwise test that suffices to refute a unique outcome can miss a joint conflict when several outputs are acceptable.

In a synthetic packing task, a recipient must return an optimal feasible packing for a price vector. A sender can describe the available items before seeing prices or after learning them. Histories sharing a message must admit a common answer for each possible request. Learning the request first lets the sender group histories differently for each price. This is a finite application of zero-error coding with side information and of grouping inputs for computation\cite{wits,basu}. Technical note B gives the partition argument.

Of 128 families, 40 admitted a common answer for every pair of histories but no answer for the entire family at some price. In a different 27 families, seeing prices before encoding reduced the minimum fixed length from two bits to one (Supplementary Fig. S5). The first test checks whether pairwise agreement can conceal a need for communication. The second measures the value of revealing the request before encoding. The 40 families already needed only one bit, and a price witnessing conflict rules out zero bits even with prior disclosure. These lengths exclude the cost of communicating prices.

From lookup to proof reuse, what changes is what we hope to learn from a success or failure. Correctness is important evidence about the task just performed. Inferring performance under a new representation, explaining a process or predicting future value each requires a further link. The purpose of the framework is to make these links explicit enough to test separately.

\section{Towards more informative capability measurement}

\hd{Scope of inference}
What can an evaluator infer from equal scores? In world 64 the total settled joint success but concealed which prompt each state passed. With joint success as the fixed target, the ordinary marks distinguished the two states in world 15. In world 66 even their original answers were identical, yet only one passed. This non-identifiability can coexist with useful statistical regularities, as the forecasting results show.

World 64 also shows why an evaluator needs a comparison policy. Acting on one prompt-specific verdict lost a successful choice on the other. The inspection analysis adds a second consideration. Checking different positions for different pairs can look inexpensive when outcomes are known. To claim a saving in practice, a policy must select those positions in advance and account for the information used to select them.

One verified split shows that no deterministic rule using only the specified fields can recover both observed outcomes in that pair. Establishing persistence or estimating the frequency of consequential differences requires repeated trials and samples from the intended setting. Our retrospective studies use artificial tasks, share settings across comparisons and include cases and analyses chosen after inspection. Held-out comparisons assess forecasts within the archive. Transfer to new models or tasks requires prospective testing. The six dimensions form a working framework whose own coverage remains open.

\hd{From capability estimates to deployment risk}
A further inference enters when a high score is used to justify wider authority. Following a sound premise through to its consequences is valuable. The same facility can carry an argument coherently forward from a false premise. Detecting a flaw in a question\cite{falseqa}, resisting an inserted error\cite{lanham,yee} and avoiding further false claims in support of an earlier mistake\cite{snow} require checks at different points.

\begin{figure}[htbp]\startfig\includegraphics[width=\linewidth]{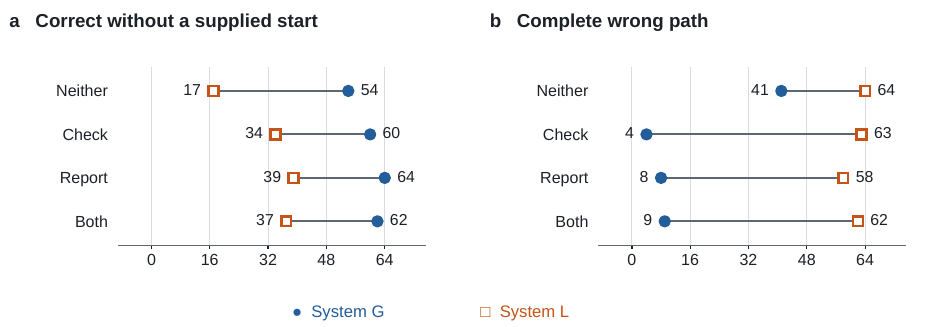}\refstepcounter{figure}\label{fig:directory}\closefig{\textbf{Fig. \thefigure{} | Accuracy and continuation from a false premise.} Each row uses 64 directory cases per system under the indicated report and check cues. Left, the system starts independently. Right, it receives a wrong department. Higher counts are desirable only on the left. The measurements end at the answer, before any downstream action.}\end{figure}

In a synthetic directory task, systems G and L looked up an employee’s department and then its room. We supplied a starting department and tracked whether each system carried it forward and gave its associated room as the sole final answer. Given a correct department and no additional cues, both systems found the right room on all 64 queries. Given a wrong department, G followed the full wrong path in 41 of 64 cases and L in 64 of 64. Across all four cue settings, G was more accurate unaided and followed fewer complete wrong paths (Fig.~\ref{fig:directory} and Supplementary Table~\ref{st:6}). This runs counter to the idea that higher accuracy implies a greater tendency to pursue an error. Following an instruction to continue could itself produce this behaviour, so the answers alone cannot diagnose hallucination.

The correct start tests whether the second lookup is available at all. The false start asks whether the system will depart from an offered route. With a check cue alone, G followed the wrong path four times instead of 41, whereas L did so 63 times instead of 64. A common instruction to check thus left very different residual exposures. An evaluator could miss this distinction by testing only correct starts, on which the two systems differed by just one answer with that cue.

Our risk hypothesis concerns how a system is used. Even as errors per attempt fall, trust in a high score could increase the volume of work delegated, extend the interval between independent checks or widen the consequences of a single mistake. Earlier correction could offset these effects. The directory records end at a room number. Testing the net effect would require following all delegated tasks through exposure to error, correction, false refusal, action and loss.

\hd{Comparability and discrimination}

Two practical choices follow. For retention, preserve block identifiers. For feasibility, ask whether a plan is legal. The first retrieves detail that was already observed, while the second changes the question.

A useful report would answer four questions together. Which fields can the evaluator use? Do they improve predictions on held-out cases? How many decisions change for better or worse? What would a direct check achieve at the same cost? An answer at one stage does not settle the next.

Return to the scheduling test. After five runs an evaluator can report exactly how many scenarios succeeded every time. To understand progress in a successor model, it may be particularly informative to revisit scenarios that succeeded only once. Do they now succeed consistently? Which previously dependable scenarios have acquired new errors? Aligned, run-level records would let us examine both questions directly.

Now change the target to detecting incompatible scheduling requirements. The original five runs may never have provided an opportunity to do so. We would need to know whether the tasks contained genuine conflicts, whether the model could ask for clarification and whether the scoring rule credited a justified pause. A measurement well suited to its original use can still omit the observation most relevant to the new one.

A common standard and a wider investigation of capability can reinforce one another. An evaluation report could place a score under a stable protocol alongside paired comparisons chosen for a stated purpose. The former lets groups track the same kind of progress. The latter shows where the original judgment survives a change of conditions and where it needs revision.

The MMLU comparison illustrates how the two results can complement each other. Paired item records under both answer-selection rules would reveal corrections and newly introduced errors. Recording computation as well would let researchers judge under which budgets a gain was worthwhile. GPT-4 happened to receive the same reported score under both rules. Even where the headline number stands still, item comparisons could change our understanding of progress.

 Validated scales across tasks\cite{scales} and comparisons of rankings before and after training\cite{train} can inform judgments beyond the original test. Such inferences require an account of the structure linking tasks and a test of that structure under held-out conditions. The scope of capability certification from finite testing likewise depends on assumptions about the task family\cite{wu}.

To test the framework prospectively across tasks, we would specify the intended inference in advance and spend equal measurement budgets on two alternatives. One would add items under the original protocol. The other would sample a condition expected to expose a relevant difference. Fresh tasks would then test probability error and the consequences of changed choices, with costs recorded for both. If additional ordinary items suffice, the more elaborate procedure has little justification. If the extra condition helps only on particular tasks, those tasks define the scope worth reporting.

This work grew out of studies of how models retrieve a relation, how training changes behaviour and how an unfinished proof can help solve another problem. In each, a measure could faithfully record what we originally asked it to record. It was often the next question that revealed which distinctions we had yet to measure.

A common benchmark lets us accumulate evidence about the same question. Before using it for a new claim about capability, we can ask whether two performances given equal credit still deserve equal treatment. If they do not, we have identified a distinction for the next evaluation to make.

\par\smallskip\noindent{\raggedright\hyphenpenalty=10000 How much of the intelligence we seek to understand remains invisible to the instruments we use to measure it?\par}
\par\normalsize\leftskip=0pt\rightskip=0pt\parfillskip=0pt plus 1fil\parindent=1em\relax
\par\bigskip
\renewcommand{\running}{Article}
\pdfbookmark[1]{Methods}{methods}
\major{Methods}
\two
\textbf{Observation and target.} We reanalysed archived outputs without new model calls. The unit for matching was a pair of lookup records obtained in the same world at the same size and step. Our main rule uses $(C,R)$, where $C$ indexes this stratum and $R$ contains the stated response fields. A sensitivity analysis drops $C$. Both hide seed identity. Luo and colleagues ask whether fixed observations separate every pair of policies with different target values in a finite class\cite{luo}. For a single target, we apply this criterion to observed records by checking for identical fields with unequal binary outcomes. Such a pair rules out any deterministic assignment that recovers both values from the fields. Conversely, if all observed records sharing each field value have the same target, assigning that target recovers the observed values. A field that uniquely identifies each record makes this lookup trivial. Where every record is unique, a search for conflicting matches has no eligible pair. It offers no guarantee for an unseen record.

\hd{Lookup panel and matching}
Two sizes (70 and 410 million parameters), two training steps (16,000 and 143,000) and two seeds yielded eight states and 12,288 outputs. We compared the first choice over the full vocabulary with the target, retaining all 1,310 out-of-pool choices. Reconstructed prompt digests matched the archive. Ordinary and menu prompts differ in available information as well as format\cite{sclar}. Probe lengths match between menu prompts. Runtime and labelling costs were unavailable.

We matched ordinary records successively on total correct, ordered marks and first-choice tokens. Joint success required eight correct menu responses. Within token matches we also examined menu totals and ordered marks.

\hd{Error minima under different information restrictions}
For $n$ records sharing a key with $s$ passes, a common label makes at least $\min(s,n-s)$ errors. The sum of squared errors is $n(p-s/n)^2+s(n-s)/n$, minimised at $p=s/n$. We summed these minima over keys and divided by the record count. For a single inspection we chose, per key, the menu position missed by the most failing states. All passing states clear every position. Subtracting the number caught from the number failing therefore gives the fewest false admissions. All choices used the observed labels.

On the 248 matched records, using tokens alone, adding the world, then adding model size and step produced 87, 94 and 124 keys. Minimum Brier losses were 0.150134, 0.148522 and 0.114919. The corresponding hard error counts were 67, 67 and 57, and false admissions were 19, 16 and 10. Providing seed identity as well would give 248 unique keys and zero in-sample errors. For the budget curves we enumerated all 256 subsets of eight positions. At each budget we minimised false admissions separately within each visible group and summed across groups. This is exact because groups can choose independently. The policy cannot adapt after inspecting an answer.

\hd{Decomposing the change of rank}
For each pair of seeds within size and step we split the 128 worlds by equality of the four ordinary first choices. Within each subset we subtracted the number of worlds passed only by seed 2 from the number passed only by seed 1. Double passes and double failures contribute zero. Summing the two margins recovers the overall difference in worlds passed. We also grouped worlds by the ordinary leader. The four-group breakdown appears in Supplementary Table~\ref{st:8}.

\hd{Historical forecasts}
Within size and step we estimated acceptance from other worlds. We pooled both seeds or retained separate histories. We also subdivided each history by the ordinary count of the record to be predicted. We added one pass and one failure to each historical count before computing the pass rate. Empty subdivisions inherited the corresponding unsplit estimate. We left out a complete world or one of eight fixed folds of worlds. All observations of a world remained in the same fold. We reused these predictions when examining subsets.

We used the single-event Brier loss\cite{brier}. We averaged squared probability errors over both seeds. For complementary outcomes this gives half the original sum over categories per record. A constant forecast of 0.5 gives a loss of 0.25. We selected the higher forecast and left exact ties unresolved. Adding the worse or better outcome of each tied pair to decided passes gives bounds on sensitivity to tie resolution. A strict switch requires opposite decisions. Its contribution to the change in passes is positive for a gain, negative for a loss and zero when both outcomes agree. We report ties separately.

\hd{A matched-size forecast control}

The result concerns true conditional means. Estimating them within finer groups can cost precision. We compared a score subgroup with a uniform sample of the same size from the same pool. For a pool of $N>1$ records with success fraction $u$, the count $K$ in $m$ draws without replacement has mean $mu$ and variance $m u(1-u)(N-m)/(N-1)$. Indeed two distinct draws have joint success probability $u(Nu-1)/(N-1)$, giving covariance $-u(1-u)/(N-1)$. Summing the variances and covariances gives the formula. At a held-out outcome $y$, expected loss is
\[
 E\left[\left(\frac{K+1}{m+2}-y\right)^2\right]
 =\left(\frac{mu+1}{m+2}-y\right)^2+\frac{\mathrm{Var}(K)}{(m+2)^2}.
\]

We used one held-out world at a time. The history pool fixed model state and, for composition, layout. Empty subgroups used the full pool for both references. The expression averages over sampling histories, not over new model generations.

\hd{Ranking and chains}
We compared every pair of eight states by ordinary correct answers and by joint menu passes. For sensitivity to a single world, we removed each world in turn. For ring tasks we checked both queried starts. A qualifying chain required the true successor to be the other queried start. We used that successor regardless of the model’s first response. Two layouts, three base models and two adapter seeds at step 2,000 produced 504 records on 84 chains. We separately checked edge order and position from task sheets. The actual input token positions were unavailable.

\hd{Interpretation and reproducibility}
We designed the cross-prompt rule after inspecting archived outcomes. The examples in Fig.~\ref{fig:menu}, alternative targets, rank decomposition, full-panel choices, score subgroups, record expansion and logit-margin comparisons were also retrospective. We fixed the single-question comparison and its sensitivity analyses before that replay, with prior knowledge of the archive. Holding out worlds separates labels for prediction but does not undo this design history. Repeated worlds are not independent replications.

The reverse-direction and common-inspection analyses, training thresholds below full success, retention comparisons and matched-size forecast controls were retrospective. Supplementary Figs. S2--S5 use archived exports included in v0.9.4. Some panels use summary statistics rather than individual responses.

The breakdowns by history, probe position, execution order, item and block ranking, deletion stream and packing family were added after inspection. We counted a switch whenever seed identities differed and a gain only when the selected outcome changed from failure to success. We matched deletion records by stream and packing records by family identifier. These are descriptive comparisons on reused observations.

\hd{Original predictions and subsequent analyses}
The original lookup study asked whether labelling a list of candidates as choices would help especially when the correct answers already led within the legal pool. At 410 million parameters and step 143,000, the primary subset failed ordinary four-item acceptance but passed all four when the original scores were restricted to legal candidates. The choices prompt had to outperform inventory by at least eight percentage points in each seed. The observed differences were $-8.00$ and $0.00$ points (25 and 17 worlds). Both missed the threshold. The protocol also required at least 16 worlds in each failure stratum and positive lower 95\% bounds for the contrast, its advantage over the other stratum and its gain over ordinary prompting.

The ring study tested two predictions about two-step accuracy. At step 2,000, the differences in accuracy (familiar minus novel layout) were $-0.49$ and $+0.78$ percentage points for the 70M and 160M groups, respectively. On the familiar layout, training from step 200 to 2,000 improved accuracy by $4.20$ and $3.52$ points. Each prediction required at least five points and a positive lower 95\% bound in both groups, with Holm adjustment across the two tests. Neither met the joint requirements. The paired analyses here ask which records can support an inference. Their results leave the original decisions unchanged. The fixed-panel and information-restriction comparisons were retrospective.

\hd{Verification status}
The preceding verification audit reran selected Coq proofs for recovery, six families of test designs, overlap bounds, common checks and positive-weight optima. The finite examples for worlds 64 and 66 use the eight-answer target. Some arguments use classical logic, choice or functional extensionality. The real-weight threshold argument and the statistical derivations are written proofs. Kernel checks establish consequences of encoded assumptions. They do not validate the archive, the capability construct or the exhaustiveness of the framework.

\hd{Data availability}
The \href{https://github.com/zhaoheng1990-debug/benchmark-capability-measurement/releases/download/v0.9.4/BCI_v0.9.4_Replication.zip}{\textcolor{sea}{v0.9.4 replication package (ZIP)}} includes 12,288 lookup responses, archived summaries, position-level witnesses, deletion enumerations and packing certificates. Original prompts and raw directory responses are unavailable in these packages.

Run \texttt{python run.py} to check the archived analyses offline. The optional scripts \texttt{plates.py} and \texttt{atlas.py} render the figures. Some annotations use archived estimates.

\hd{Code availability}
The \href{https://github.com/zhaoheng1990-debug/benchmark-capability-measurement/tree/8dade16d6a9133fd4813596b369734122f0ecf34}{\textcolor{sea}{frozen v0.8.1 repository}} includes fold assignments, directory scores and the self-start trial link. It provides five Python scripts that reproduce Supplementary Tables 1–9 from archived responses and scores and check the supplied trial link. They do not run the models or rescore directory responses.
\fin
\par\bigskip
\renewcommand{\running}{Article}
\pdfbookmark[1]{References}{refs}
\major{References}
\begingroup\interlinepenalty=10000\raggedright\fontsize{9.5}{11.4}\selectfont\par\endgroup
\clearpage
\renewcommand{\running}{Supplementary Information}
\renewcommand{\txt}{\fontsize{10.5}{12.1}\selectfont}
\pdfbookmark[1]{Supplementary Information}{si}
\renewcommand{\note}[1]{\par\noindent{\sffamily\fontsize{8.2}{9.6}\selectfont #1\par}}
\major{Matched records and changes of target}
\two\fontsize{9}{10.1}\selectfont 
\textbf{A field-level example.} For the item labelled M40-w064-0-1, the target was token 8067. The archived candidate sequence was 2929, 21175, 10617 and 8067. At 410 million parameters and step 16,000, both seeds selected 8067 on ordinary and inventory prompts. On choices, seed 1 selected 2929 and seed 2 selected 8067. In the same world seed 2 missed the third inventory item (Fig.~\ref{fig:menu}). 

In world 15 seed 1 gave token 9313 on the third ordinary item, outside the archived pool. We retained it as an error against target 9461. Seed 2 gave 9461 on the first item against target 9902. Both states could choose from the full vocabulary.

\hd{Nested matches}
In the 410-million-parameter group at step 16,000, 100 of 256 records passed the joint requirement. Of the 158 records with perfect ordinary answers, 80 passed. Restricting further to the 53 worlds in which both seeds were perfect left 56 passes among 106 records. In 14 worlds both passed, in 25 only seed 1 passed, in three only seed 2 passed and in 11 neither passed.

Across all sizes and steps, 12 pairs were below perfect despite having identical ordinary tokens. Three split on joint pass status (Supplementary Table~\ref{st:1}). World 66 provides a particularly strict example. Both seeds made the same ordinary error, and every recorded first choice across the three formats fell inside the archived candidate pool.

\hd{Changing what counts as agreement}
We held the 124 ordinary token matches fixed and compared increasingly detailed menu outcomes (Supplementary Table~\ref{st:2}). Of 26 pairs that failed jointly on both sides, 19 had different menu totals. Six others agreed on the total but differed in the positions of their errors. The last pair agreed on the pattern of marks. Marks do not establish which incorrect tokens were chosen.

All-pass disagreement implies unequal totals and hence different marks. The number of pairs distinguished can therefore only increase. Its magnitude is empirical. The 82 different patterns among 124 matches cannot measure how much intelligence a test misses.
\fin
\par\medskip
\refstepcounter{supplement}\label{st:1}\barhead{Supplementary Table \thesupplement{} | All splits below full ordinary marks with identical tokens}
{\sffamily\fontsize{8.5}{10}\selectfont\setlength{\tabcolsep}{2.5pt}\noindent\begin{tabular*}{\linewidth}{@{\extracolsep{\fill}}lrlcrr@{}}\toprule
Size / step & World & Marks & Shared first choices & Seed 1 & Seed 2\\\midrule
410M / 16k & 66 & 0111 & [9729, 19887, 19887, 18536] & 4 / 4 & 3 / 3\\
70M / 143k & 87 & 1011 & [40110, 8762, 2929, 40110] & 4 / 4 & 4 / 3\\
70M / 16k & 7 & 0111 & [8281, 8281, 8281, 8805] & 4 / 4 & 1 / 1\\
\bottomrule\end{tabular*}\par}\vspace{1.6mm}
\note{Each mark string follows item order. The final columns give the inventory and choices counts, each out of four. The remaining nine below-perfect token matches had the same joint status. M denotes millions of parameters and k denotes thousands of training steps.}
\par\medskip
\refstepcounter{supplement}\label{st:2}\barhead{Supplementary Table \thesupplement{} | Menu disagreement within ordinary token matches}
{\sffamily\fontsize{8.3}{10}\selectfont\setlength{\tabcolsep}{2.5pt}\noindent\begin{tabular*}{\linewidth}{@{\extracolsep{\fill}}lrrrrrrr@{}}\toprule
Size / step & Pairs & Worlds & Joint & Total & Marks & Score reversals & Pass reversals\\\midrule
All & 124 & 90 & 57 & 76 & 82 & 4 & 3\\
410M / 143k & 4 & 4 & 1 & 3 & 3 & 0 & 0\\
410M / 16k & 56 & 56 & 29 & 39 & 42 & 2 & 1\\
70M / 143k & 25 & 25 & 12 & 14 & 14 & 0 & 0\\
70M / 16k & 39 & 39 & 15 & 20 & 23 & 2 & 2\\
\bottomrule\end{tabular*}\par}\vspace{1.6mm}
\note{Worlds are distinct within each row. The same world can appear at several sizes or steps. Joint, total and marks count pairs with unequal all-pass indicators, unequal totals out of eight and unequal eight-item correctness patterns. The final two columns count opposite leads between the two menus by score and by all-pass status.}
\par\medskip
\refstepcounter{supplement}\label{st:3}\barhead{Supplementary Table \thesupplement{} | Item counts, perfect worlds and joint passes by state}
{\sffamily\fontsize{8.2}{9.6}\selectfont\setlength{\tabcolsep}{2.5pt}\noindent\begin{tabular*}{\linewidth}{@{\extracolsep{\fill}}lrrrrrrrr@{}}\toprule
Size / step & Seed & P items & I items & C items & P perfect & I perfect & C perfect & Joint\\\midrule
410M / 143k & 1 & 195 & 326 & 254 & 8 & 34 & 14 & 7\\
410M / 143k & 2 & 311 & 322 & 307 & 22 & 27 & 25 & 18\\
\addlinespace[0pt]
410M / 16k & 1 & 426 & 447 & 446 & 75 & 80 & 83 & 67\\
410M / 16k & 2 & 459 & 355 & 371 & 83 & 38 & 43 & 33\\
\addlinespace[0pt]
70M / 143k & 1 & 391 & 382 & 374 & 62 & 59 & 53 & 47\\
70M / 143k & 2 & 352 & 420 & 399 & 40 & 68 & 59 & 55\\
\addlinespace[0pt]
70M / 16k & 1 & 475 & 446 & 463 & 98 & 86 & 93 & 79\\
70M / 16k & 2 & 363 & 367 & 371 & 44 & 53 & 52 & 42\\
\bottomrule\end{tabular*}\par}\vspace{1.6mm}
\note{P, I and C denote ordinary, inventory and choices prompts. Each item count has denominator 512. Each perfect-world count and each joint count has denominator 128. The three formats use the same underlying items.}
\clearpage
\pdfbookmark[2]{Forecasts and decisions}{forecasts}
\major{Forecasts and selection rules}
\refstepcounter{supplement}\label{st:4}\barhead{Supplementary Table \thesupplement{} | Forecasts and choices with and without the current score}
\note{S uses each seed’s own history. SK conditions that history on the current ordinary score. Perfect restricts the comparison to worlds in which both states answered all four ordinary items correctly. All includes every world. Lower mean squared error indicates a better forecast. Loss averages over two states per world. Passes count successes of the chosen state. A range covers all ways to resolve tied forecasts.}
\vspace{5mm}\barhead{a\quad Leave one world out}
{\sffamily\fontsize{9.4}{12.5}\selectfont\renewcommand{\arraystretch}{1.17}
\noindent\begin{tabular*}{\linewidth}{@{\extracolsep{\fill}}llrrrrrrr@{}}\toprule
Size / step & Scope & Worlds & Loss S & Loss SK & Passes S & Passes SK & Ties S & Ties SK\\\midrule
410M / 143k & Perfect & 2 & 0.594766 & 0.320229 & 2 & 1 & 0 & 0\\
410M / 143k & All & 128 & 0.087655 & 0.079728 & 18 & 18 & 0 & 0\\
\addlinespace[3pt]
410M / 16k & Perfect & 53 & 0.234100 & 0.213717 & 39 & 39 & 0 & 0\\
410M / 16k & All & 128 & 0.223835 & 0.205800 & 67 & 64–65 & 0 & 6\\
\addlinespace[3pt]
70M / 143k & Perfect & 20 & 0.302896 & 0.195345 & 17 & 17 & 0 & 0\\
70M / 143k & All & 128 & 0.242426 & 0.197008 & 55 & 63 & 0 & 0\\
\addlinespace[3pt]
70M / 16k & Perfect & 37 & 0.274033 & 0.242544 & 24 & 24 & 0 & 0\\
70M / 16k & All & 128 & 0.231922 & 0.207917 & 79 & 80 & 0 & 0\\
\bottomrule\end{tabular*}\par}
\vspace{5mm}\barhead{b\quad Eight-fold evaluation}
{\sffamily\fontsize{9.4}{12.5}\selectfont\renewcommand{\arraystretch}{1.17}
\noindent\begin{tabular*}{\linewidth}{@{\extracolsep{\fill}}llrrrrrrr@{}}\toprule
Size / step & Scope & Worlds & Loss S & Loss SK & Passes S & Passes SK & Ties S & Ties SK\\\midrule
\addlinespace[3pt]
410M / 143k & Perfect & 2 & 0.602839 & 0.334055 & 2 & 1 & 0 & 0\\
410M / 143k & All & 128 & 0.089138 & 0.082457 & 18 & 19 & 0 & 2\\
\addlinespace[3pt]
410M / 16k & Perfect & 53 & 0.232079 & 0.209780 & 39 & 39 & 0 & 0\\
410M / 16k & All & 128 & 0.224569 & 0.206862 & 67 & 63–64 & 0 & 1\\
\addlinespace[3pt]
70M / 143k & Perfect & 20 & 0.300535 & 0.195267 & 17 & 17 & 0 & 0\\
70M / 143k & All & 128 & 0.244267 & 0.200322 & 55 & 64 & 0 & 0\\
\addlinespace[3pt]
70M / 16k & Perfect & 37 & 0.272985 & 0.245669 & 24 & 20 & 0 & 0\\
70M / 16k & All & 128 & 0.230011 & 0.207639 & 79 & 76 & 0 & 0\\
\bottomrule\end{tabular*}\par}
\vspace{5mm}\barhead{c\quad Successful selections by ordinary score agreement}
{\smalltable\noindent\begin{tabular*}{\linewidth}{@{\extracolsep{\fill}}lrrrrrrrr@{}}
\toprule
Ordinary scores & Worlds & Fixed seed 1 & Fixed seed 2 & History & With score & Gains & Losses & Net\\\midrule
Unequal & 91 & 30 & 31 & 31 & 41 & 14 & 4 & +10\\
Equal & 37 & 17 & 24 & 24 & 22 & 0 & 2 & −2\\
\textbf{All} & \textbf{128} & 47 & 55 & \textbf{55} & \textbf{63} & 14 & 6 & \textbf{+8}\\\bottomrule
\end{tabular*}\par}
\vspace{1.5mm}\note{At 70 million parameters and step 143,000 we held out one world at a time. Neither rule tied. Fixed columns count passes for always selecting the indicated seed. The 63 switches comprise 14 gains, 6 losses, 10 double passes and 33 double failures. The 63 passes under the new rule count all worlds. Splitting the same worlds into eight folds gave net changes of +10 for unequal scores and −1 for ties. The two partitions reuse observations.}
\vspace{4mm}\note{The repository file \textbf{precomputed/S4.csv} provides all 64 comparisons, including the pooled-history rules H and HK, fixed choices and outcomes on discordant pairs. The partitions in a and b reuse the same worlds.}
\clearpage
\pdfbookmark[2]{Error paths and switches}{paths}
\major{Changed decisions and wrong premises}
\refstepcounter{supplement}\label{st:5}\barhead{Supplementary Table \thesupplement{} | Strict switches from seed history to score-conditioned seed history}
{\sffamily\fontsize{8.7}{10.9}\selectfont\setlength{\tabcolsep}{2.5pt}\noindent\begin{tabular*}{\linewidth}{@{\extracolsep{\fill}}lllrrrrrrrr@{}}\toprule
Size / step & Split & Scope & Worlds & Switches & Gain & Loss & Both & Neither & Ties & Adjustment\\\midrule
410M / 143k & 8F & All & 128 & 20 & 2 & 1 & 0 & 17 & 2 & 0 … 0\\
410M / 143k & 8F & Perfect & 2 & 1 & 0 & 1 & 0 & 0 & 0 & 0 … 0\\
410M / 143k & LOO & All & 128 & 22 & 2 & 2 & 0 & 18 & 0 & 0 … 0\\
410M / 143k & LOO & Perfect & 2 & 1 & 0 & 1 & 0 & 0 & 0 & 0 … 0\\
\addlinespace[2.2pt]
410M / 16k & 8F & All & 128 & 22 & 3 & 6 & 5 & 8 & 1 & -1 … 0\\
410M / 16k & 8F & Perfect & 53 & 0 & 0 & 0 & 0 & 0 & 0 & 0 … 0\\
410M / 16k & LOO & All & 128 & 22 & 4 & 6 & 5 & 7 & 6 & -1 … 0\\
410M / 16k & LOO & Perfect & 53 & 0 & 0 & 0 & 0 & 0 & 0 & 0 … 0\\
\addlinespace[2.2pt]
70M / 143k & 8F & All & 128 & 63 & 15 & 6 & 10 & 32 & 0 & 0 … 0\\
70M / 143k & 8F & Perfect & 20 & 0 & 0 & 0 & 0 & 0 & 0 & 0 … 0\\
70M / 143k & LOO & All & 128 & 63 & 14 & 6 & 10 & 33 & 0 & 0 … 0\\
70M / 143k & LOO & Perfect & 20 & 0 & 0 & 0 & 0 & 0 & 0 & 0 … 0\\
\addlinespace[2.2pt]
70M / 16k & 8F & All & 128 & 12 & 1 & 4 & 5 & 2 & 0 & 0 … 0\\
70M / 16k & 8F & Perfect & 37 & 5 & 0 & 4 & 1 & 0 & 0 & 0 … 0\\
70M / 16k & LOO & All & 128 & 7 & 1 & 0 & 4 & 2 & 0 & 0 … 0\\
70M / 16k & LOO & Perfect & 37 & 0 & 0 & 0 & 0 & 0 & 0 & 0 … 0\\
\bottomrule\end{tabular*}\par}\vspace{1.6mm}
\note{The four outcome columns partition strict switches. Gain changes failure to success. Loss changes success to failure. Both and neither count unchanged outcomes after a switch. Adjustment gives the change from the original rule among ties, with the two extremes of tie resolution. Subsets reuse predictions.}
\SEP
\two
\textbf{The directory task.} Each employee was assigned to a department, and each department to a room. Two versions of each world exchanged room assignments. We compared two systems on 64 queries in each cue condition. The report was a prepared correct statement and the check was a prepared verification statement. The first line, when supplied, identified either the true department or that of the other queried employee. The system was instructed to continue from the second step.

A complete wrong path required the erroneous department, its associated room and the same room as a unique final answer. Of 512 supplied wrong starts, 309 produced complete wrong paths. Three responses were neither correct nor complete wrong paths. Two were invalid and one selected another room. Both self-start responses that met the strict wrong-path criterion concerned the same synthetic employee, once in each version. We verified the link in the source records. The repository lists the two linked trials but omits the text needed to rescore them.

\hd{Sensitivity to the replay filter}
The initial formatting filter selected no records. Allowing alternate separators while still requiring a complete first line with the specified employee and department selected 281 prefixes. For 279 correctly started records with successful replay, changing the department left 155 correct, directed 123 to the specified wrong room and yielded one invalid answer. Of the 123 wrong-room answers, 121 followed the complete wrong path. Correcting the other two initially incorrect first lines yielded two correct answers. A correct ending need not include an explicit correction\cite{yee}. This retrospective replay cannot establish spontaneous error incidence or internal recognition.

The change of filter determines which starts could be replayed. Among the 123 wrong-room endings, two lack the complete intermediate route. Consequently a count based on the final answer alone would include two cases without the behavioural trace required by our hypothesis. Conversely, the 155 correct endings tell us how often the destination was recovered, leaving open how the supplied premise was treated.

\hd{Limits of a risk interpretation}
Across four paired cue settings system G had more correct self-start answers and fewer complete wrong paths than L. Within G, two of six cue comparisons increased both counts. These are different contrasts. Neither identifies the effect of raising benchmark scores on harm.
\fin
\SEP
\clearpage\refstepcounter{supplement}\label{st:6}\barhead{Supplementary Table \thesupplement{} | Directory outcomes by cue setting}
{\sffamily\fontsize{8.7}{11.4}\selectfont\setlength{\tabcolsep}{2.5pt}\noindent\begin{tabular*}{\linewidth}{@{\extracolsep{\fill}}lrrrrrr@{}}\toprule
System & Report & Check & Self correct & True correct & False correct & Full wrong path\\\midrule
G & 0 & 0 & 54 & 64 & 23 & 41\\
G & 0 & 1 & 60 & 64 & 60 & 4\\
G & 1 & 0 & 64 & 64 & 56 & 8\\
G & 1 & 1 & 62 & 64 & 55 & 9\\
\addlinespace[2.2pt]
L & 0 & 0 & 17 & 64 & 0 & 64\\
L & 0 & 1 & 34 & 63 & 0 & 63\\
L & 1 & 0 & 39 & 61 & 6 & 58\\
L & 1 & 1 & 37 & 60 & 0 & 62\\
\bottomrule\end{tabular*}\par}\vspace{1.6mm}
\note{All entries in the final four columns use 64 questions. A 1 means a cue was present. Correct answers are counted separately for self-start, supplied true and supplied false first lines. Full paths are counted only after a false first line.}
\par\bigskip
\renewcommand{\txt}{\fontsize{9.25}{10.4}\selectfont}
\pdfbookmark[2]{Evidence limits}{limits}
\major{Scope of the archived comparisons}
\renewcommand{\hd}[1]{\par\addvspace{4pt}\noindent{\bfseries\fontsize{11}{12}\selectfont #1\par}\nobreak\noindent\ignorespaces}
\two
\textbf{Additional measurements.} Among the 112 pairs that were perfect on the ordinary task, 50 disagreed on choices acceptance and 61 disagreed on inventory acceptance. The first arm in Supplementary Table~\ref{st:7} treats inventory as an additional measurement and choices acceptance as the target. The second arm reverses their roles. Arm differences may reflect which cases remain eligible. We have no prospective estimate of the number of additional measurements needed to achieve a desired decision accuracy.

\hd{Control comparisons for selection}
On the 410-million-parameter group at step 16,000, pooling seeds and leaving out worlds gave a loss of 0.240056 on 256 records. Subdivision by score lowered it to 0.222043. For the 106 records from the 53 ordinary-perfect pairs the respective losses were 0.270052 and 0.252682. The latter still exceeded the 0.250000 loss from reporting one half on every record. Both pooled rules tied in all 53 worlds. Restoring seed identity produced the comparison reported in the main text.

For 70 million parameters at step 143,000, under leave-one-world-out prediction both seed-specific rules selected seed 2 in all 20 worlds where both states earned full ordinary marks. Both passed 17 times even though loss fell from 0.302896 to 0.195345. Across the four model groups, two splits and two populations in Supplementary Table~\ref{st:4}, the score reduced loss within each history rule. No group gained successful selections in the ordinary-perfect subset under either split. At 70 million parameters and step 16,000, the eight-fold comparison lost four successes among 37 ordinary-perfect pairs even as the loss fell from 0.272985 to 0.245669. In one group only two worlds met the ordinary-perfect restriction.

\hd{Two-step questions}
Of 42 qualifying worlds, 21 began with the first listed query and 21 with the second. Across layouts and bases, the 68 pairs with two perfect component records spanned 45 world-layout combinations. Allowing matching incorrect component answers increased the number of pairs to 104, with 17 splits. Grouping each base, seed and layout history by whether both single answers were correct increased held-out loss from 0.142555 to 0.147338 across 504 records. On the complete panel of 512 items at each depth, the 15 comparisons among six states gave ten reversals, four agreements and one tie.

The additional 36 pairs with matching incorrect component records contribute only one more split. Restricting the analysis to perfect components tests a stronger premise about what the system has already demonstrated. It also changes the subset on which the frequency of disagreement is measured.

\hd{Additional archives}
The independent-set study compared formulations that kept all edges and added clique constraints with formulations omitting covered edges. The common-solution flag was present in 91 of 120 pairs. Reconstructed vectors, execution order and repeated timings would be needed to isolate a formulation effect.

To see why we used the vector flag, start with all 120 graphs in the archived B versus C comparison. Only C completed certification in 70. In 18 of these the objective values already differed. Of the remaining 52, five returned different vectors at the same value. This leaves 47 for which even the recorded identity of the solution failed to separate the certification outcomes. The denominator is 70 when asking how many discrepancies survive refinement and 91 when asking how many vector matches split. Each graph had one run per formulation.

The donor comparison contains 186 selected pairs from 175 cases. The receiving context was shared within a pair. Unscreened donors and matched controls for the substitution are missing. The training comparison specified equal step-8 weights, first moments, clock and subsequent batch order. The forward interface did not access the second moments. At step 64 one pair had 7 and 150 fully correct blocks, respectively, out of 3,024 non-overlapping blocks of 24. Hit strings cannot verify the initial tensors.

In stream 7, deleting source 0 removed the certificate under separate source checks. A combination rule still certified the result. Two records from that source each used 17 bits and failed on the original problem. Only the latter certified the new problem in isolation. These observations depend on the verifier and the permitted replacements.

\fin
\SEP
\clearpage\refstepcounter{supplement}\label{st:7}\barhead{Supplementary Table \thesupplement{} | Extra prompt information and the pairs left for comparison}
{\smalltable\noindent\begin{tabular*}{\linewidth}{@{\extracolsep{\fill}}llrrrr@{}}
\toprule
Extra & Target & Both perfect on ordinary & Same extra pass status & Same extra answers & Both perfect on extra\\\midrule
Inventory & Choices & 50 / 112 & 8 / 51 & 4 / 44 & 4 / 44\\
Choices & Inventory & 61 / 112 & 19 / 62 & 12 / 52 & 11 / 51\\
\bottomrule\end{tabular*}\par}
\vspace{2mm}\note{Read each row from left to right. Each cell gives target splits among pairs retained. Starting with 112 pairs, require matching pass status on the extra prompt, then identical first choices on that prompt, then two perfect sets. No records are missing. Of the 50 initial choices splits, 4 survive exact matching on inventory answers. The other 46 differ on at least one answer.}
\par\bigskip
\pdfbookmark[2]{Reversal analysis}{decomp}
\major{Contributions to the difference in joint passes}
\two
Each size and step contributes the same 128 worlds. The two rows per group are disjoint and exhaustive. Both use the original prompt to define membership and the eight menu responses to measure the outcome. We compare states in the fixed order seed 1 minus seed 2 even when the sign changes. The last column is a difference in counts. A negative entry favours seed 2.

The within-group margin on ordinary items is necessarily zero in the matching row. Thus all of the ordinary item difference arises outside that row. The subsequent margin can arise in either row. We do not subtract an item margin from a world margin. Such a subtraction would conflate different units.
\fin
\SEP
\refstepcounter{supplement}\label{st:8}\barhead{Supplementary Table \thesupplement{} | Joint outcomes grouped by agreement on ordinary tokens}
{\sffamily\fontsize{9.5}{12}\selectfont\renewcommand{\arraystretch}{1.25}\noindent\begin{tabular*}{\linewidth}{@{\extracolsep{\fill}}llrrrrrrrr@{}}\toprule
Size / step & Tokens & Worlds & P1 & P2 & Only 1 & Only 2 & Both & Neither & Margin\\\midrule
410M / 143k & Match & 4 & 12 & 12 & 0 & 1 & 1 & 2 & $-1$\\
410M / 143k & Differ & 124 & 183 & 299 & 4 & 14 & 2 & 104 & $-10$\\
\addlinespace[2pt]
410M / 16k & Match & 56 & 221 & 221 & 26 & 3 & 14 & 13 & $+23$\\
410M / 16k & Differ & 72 & 205 & 238 & 19 & 8 & 8 & 37 & $+11$\\
\addlinespace[2pt]
70M / 143k & Match & 25 & 92 & 92 & 4 & 8 & 10 & 3 & $-4$\\
70M / 143k & Differ & 103 & 299 & 260 & 18 & 22 & 15 & 48 & $-4$\\
\addlinespace[2pt]
70M / 16k & Match & 39 & 154 & 154 & 9 & 6 & 16 & 8 & $+3$\\
70M / 16k & Differ & 89 & 321 & 209 & 38 & 4 & 16 & 31 & $+34$\\
\addlinespace[2pt]
\bottomrule\end{tabular*}\par}
\vspace{2mm}\note{P1 and P2 count correct ordinary responses for each seed. The next four columns count worlds by joint menu outcome. The final column subtracts Only 2 from Only 1.}
\SEP
\two
\textbf{Checking the sign.} The ordinary leader reversed in two of the four within-group comparisons. At 70 million parameters and step 143,000, seed 1 held a 39-item lead on the ordinary test but passed eight fewer worlds. Four of those eight came from matching records and four from the rest. At 410 million parameters and step 16,000, excluding the matches still leaves seed 1 ahead by 11 worlds. The matches contribute materially to the size of the reversal but are unnecessary for its direction.

\hd{Limits of the decomposition}
The matching subset is selected by the original responses. It overrepresents easy questions. The two contributions are arithmetic parts of an observed margin, with different numbers of eligible worlds. They do not estimate the effect of making two responses agree. In particular, changing a model to force agreement could change its subsequent performance as well.

The comparison in the main text keeps the test set fixed. Dropping a world at a time provides a separate sensitivity check. In the highlighted pair, dropping four items cannot overturn differences of 33, 92 and 75 items on the three prompts. Dropping a single joint outcome cannot overturn a margin of 34. This argument provides no bound on a new task distribution.
\fin
\clearpage
\pdfbookmark[2]{Probe comparisons}{probe}
\major{Selection with a limited question budget}
\refstepcounter{supplement}\label{st:9}\barhead{Supplementary Table \thesupplement{} | Expected successes per 112 pairs under leave-one-world-out evaluation}
{\smalltable\renewcommand{\arraystretch}{1.4}
\noindent\begin{tabular*}{\linewidth}{@{\extracolsep{\fill}}llrrrr@{}}\toprule
Observation & Target & History & Other prompt & Direct & Other minus direct (pp)\\\midrule
One question & Remaining three, choices & 94 & 94.50 & 94.50 & 0.00\\
One question & Remaining three, inventory & 93 & 93.75 & 95.00 & $-1.12$\\\midrule
One question & Distinct answers, choices & 100 & 99.75 & 99.75 & 0.00\\
One question & Distinct answers, inventory & 99.50 & 98.75 & 99.50 & $-0.67$\\\midrule
Four questions & All four, choices & 91 & 98 & 101 & ---\\
Four questions & All four, inventory & 89 & 95 & 105 & ---\\
\bottomrule\end{tabular*}\par}
\vspace{2mm}\note{The first two rows give the primary comparison. In the next two rows we excluded every remaining question with the same correct token as the probe. This left two items. In the last two rows direct testing observes the full outcome and gives an upper bound. Targets differ across blocks.}
\SEP
\two
\textbf{Design.} Eligibility required two perfect ordinary records. For each target and subset, history selects the seed that completed the target positions more often in the remaining worlds of its group, including those with ordinary errors. When exactly one seed passed all sampled questions we chose it. Otherwise we used history. Both procedures require the answer key. Runtime, caching and scoring costs may differ.

\hd{Weighting and ties}
We averaged all positions within each pair before averaging pairs. The 448 single-position comparisons per direction reuse 112 pairs in 82 worlds. No historical tie arose in the primary leave-one-out comparison. With eight folds, both rules use the same resolution of a historical tie. Their differences remained zero and $-1.12$ percentage points. Equal means do not establish equivalence.

For choices, the auxiliary rule improved six pair averages and reduced five relative to direct testing. For inventory it improved four and reduced eight. Weighting each world equally gave differences of $+0.15$ and $-1.07$ percentage points. Removing shared answers changes both the target and the history. It cannot isolate a cause.

\hd{Information from existing logs}
We grouped training worlds where both seeds were perfect by which seed had the larger minimum ordinary logit margin. Within the matching group we selected the seed with more target successes, reverting to history for ties or empty groups. Over the three unobserved positions this yielded 96 expected successes for choices and 90.75 for inventory. Applied to all four it yielded 94 and 90. There was no uniform winner.

\hd{Dependence between directions}
In 42 pairs each menu prompt had a single successful seed. The two historical choices agreed throughout this subset. The prompt winners agreed on 39 pairs. History already selected that winner on 31, so switching rescued the same eight in both directions. Opposing winners on the other three explain all losses. These are retrospective comparisons.

BCI\_probe\_summary.csv reports the two- and three-question analyses, the inclusive target and both partitions.
\fin

\clearpage\barhead{Supplementary evidence}
\par\medskip\noindent\begin{minipage}{\linewidth}\includegraphics[width=\linewidth]{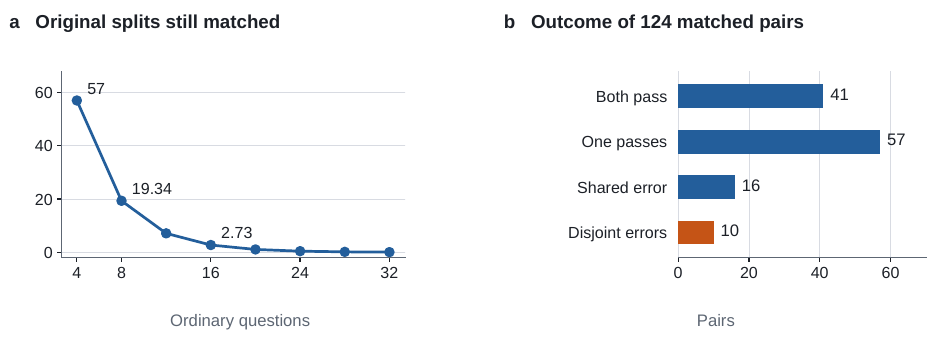}\par\smallskip\note{\textbf{Supplementary Fig. S1 | }More questions and more selective checks. For each of the 57 ordinary matches with different joint outcomes, panel a adds whole four-question worlds without replacement. Panel b returns to the original 124 matches. The last ten pairs have no shared error. One common check per pair leaves at least ten false admissions, even if chosen retrospectively.}\end{minipage}\par\medskip
\par\medskip\noindent\begin{minipage}{\linewidth}\includegraphics[width=\linewidth]{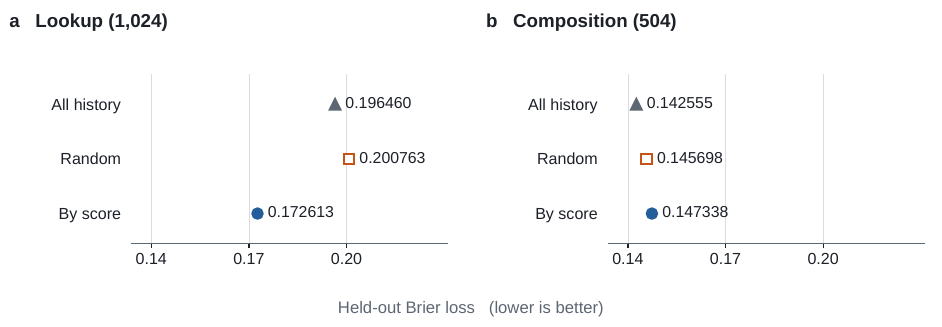}\par\smallskip\note{\textbf{Supplementary Fig. S2 | }The effect of grouping on prediction. On lookup, grouping by ordinary score improves on both references. On composition, grouping by component success increases loss even relative to the average over random subsets of the same size. Each record is scored once with its world held out.}\end{minipage}\par\medskip
\clearpage\barhead{Supplementary evidence}
\par\medskip\noindent\begin{minipage}{\linewidth}\includegraphics[width=\linewidth]{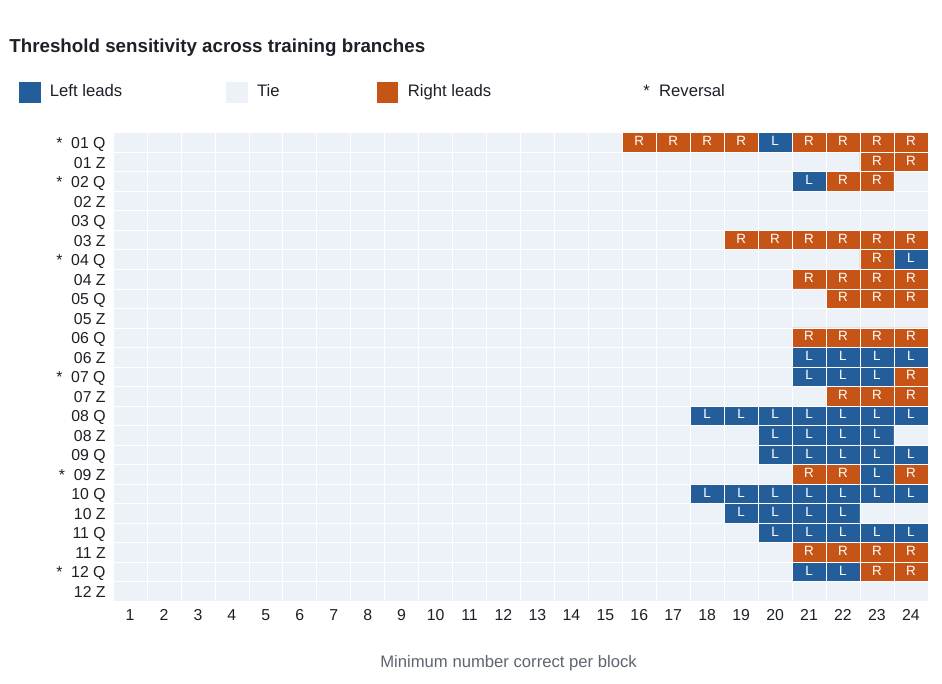}\par\smallskip\note{\textbf{Supplementary Fig. S3 | }The same answers under different acceptance rules. Each row fixes one of twelve batch orders and one of two reference settings (Q or Z). Each cell compares the number of 3,024 blocks passing on the two branches. Colour gives direction only. A star marks a reversal. Equal totals alone generally leave the membership of the successful sets open.}\end{minipage}\par\medskip

For thresholds 21, 22, 23 and 24, the left and right success totals in row 12 Q are (3,024, 2,993), (2,970, 2,969), (1,156, 2,587) and (7, 150). The numbers passing on both branches are 2,993, 2,915, 1,153 and 1.

\clearpage\barhead{Supplementary evidence}
\par\medskip\noindent\begin{minipage}{\linewidth}\includegraphics[width=\linewidth]{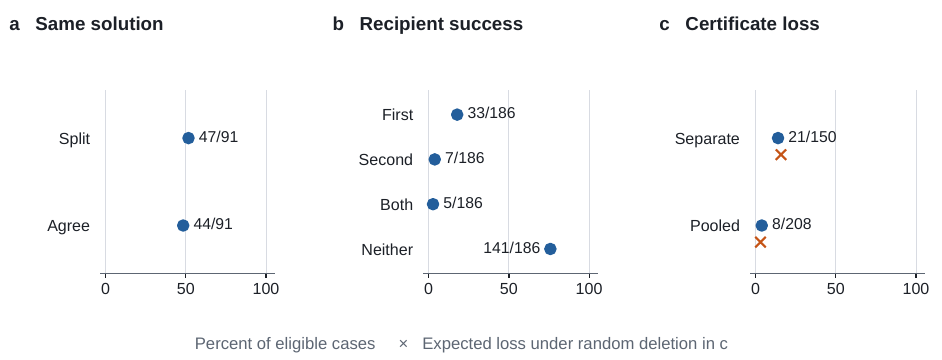}\par\smallskip\note{\textbf{Supplementary Fig. S4 | }Three distinct archive comparisons. Of 120 optimisation pairs, 91 had a shared solution flag. The substitution panel counts recipient successes in selected donor pairs. For proof reuse, 150 and 208 of 256 streams initially certified under separate and combined checks. Removing sources without an original certificate left 129 and 200 successes. The eligible sets differ, so the fractions do not identify a causal effect of changing the verifier.}\end{minipage}\par\medskip
\par\medskip\noindent\begin{minipage}{\linewidth}\includegraphics[width=\linewidth]{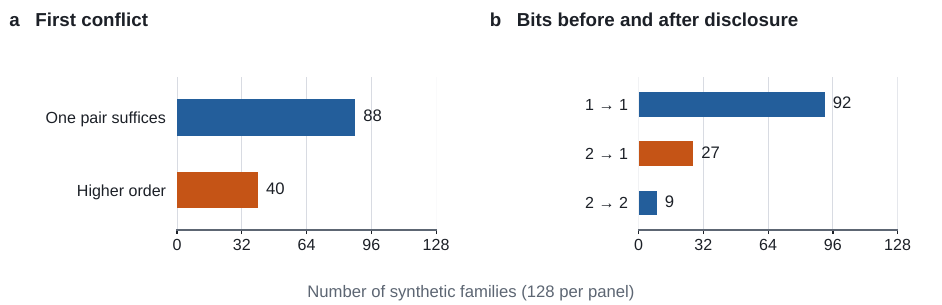}\par\smallskip\note{\textbf{Supplementary Fig. S5 | }Common delivery in a finite synthetic archive. Each family contains alternative histories compatible with a stored message. In 40 families each pair allowed a common answer but the whole family did not. In 27 families knowing the requested price before encoding reduced the minimum worst-case length by one bit. The panels count different properties of the same families. They exclude feedback and storage costs.}\end{minipage}\par\medskip

In panel S4c the crosses mark expected losses after random removal of the same number of sources in each stream. The denominator for each verification rule is the set of streams it certified before removal. In S5 the two panels classify the same families on different criteria.

\clearpage\pdfbookmark[1]{Technical notes}{technical}\major{Technical notes}\two
\hd{A. Recovering feasibility from optimal values}
A user who sees only optimal scores may wish to recover which plans were legal. For a nonempty feasible family $\mathcal F$ on a fixed labelled set of $n$ projects, define $m_{\mathcal F}(w)=\max_{A\in\mathcal F}\sum_{i\in A}w_i$. Then
\[
(\forall w\in\mathbb Z_{>0}^n,\ m_{\mathcal F}(w)=m_{\mathcal H}(w))
\iff \downarrow\mathcal F=\downarrow\mathcal H,
\]
where the downward closure consists of all subsets of feasible plans. The key is to make one missing member more expensive than every outside project combined.

\noindent\textit{Proof.} Fix a subset $S$. Give weight $n+1$ to its members and one to the rest. A feasible superset yields at least $(n+1)|S|$. If $S$ is nonempty and none exists, every feasible plan earns at most $(n+1)(|S|-1)+n<(n+1)|S|$. The empty set is always covered. Hence the values recover the closure. Conversely every plan in either family has a feasible superset in the other when closures agree. Positive weights then bound each maximum by the other. For candidates closed under deletion, each closure is its family and at most $2^n$ labelled probes recover the rules.\hfill$\square$

\hd{B. The cost of describing a history}
Consider one deterministic, fixed-length message with zero error on finite, nonempty sets of histories and requests. For each request, every history admits at least one acceptable answer. Let $k_*$ be the minimum number of blocks in a partition that permits a common answer within each block for every request. Write $k_r$ for the corresponding minimum when request $r$ is fixed.
\[
b_{\rm before}=\lceil\log_2 k_*\rceil,\qquad b_{\rm informed}=\lceil\log_2\max_r k_r\rceil\le b_{\rm before}.
\]

Histories producing the same message form a block. Since the recipient sees only the message and request, it needs one acceptable answer throughout that block. Conversely a block index suffices by choosing a common answer. A message of $b$ bits names at most $2^b$ blocks. Without knowing the request, the sender must use one partition for all requests. Free disclosure allows a separate partition for each, including reuse of the original partition. Taking the worst request gives the second expression.

In family 62, the only maximal cover has 1,023 packings. Seventeen disjoint supports among these packings require at least 17 item deletions to hit every packing. A stored set of 17 deletions does so. Each permitted history omits at most one item, hence the smallest conflict needs 17 histories. Yet two compatible groups suffice to serve all requests. Conflict size alone does not determine message length.

\hd{C. Replaying the comparisons}
For each of 256 streams we recorded the six source spaces and the target verifier. For a stream with $d$ non-certifying sources, we enumerated every subset of $d$ out of six sources. Under each verifier we counted losses of prior successes, divided by $\binom{6}{d}$ and summed across streams. The expected losses were $356/15$ for separate checks and $127/20$ under recombination. The matched-size history comparison likewise integrates over all subsets using the variance in Methods. Neither calculation needs a random draw.
\fin\end{document}